\documentclass[11pt]{article}
\usepackage{setspace}
\usepackage[utf8]{inputenc}
\usepackage{amsmath}
\usepackage{amsthm}
\usepackage{amsfonts}
\usepackage{graphicx}
\usepackage{verbatim}
\usepackage{authblk}
\usepackage[normalem]{ulem}
\usepackage{booktabs}
\usepackage{amssymb}
\usepackage[dvipsnames]{xcolor}
\usepackage[titletoc,title]{appendix}
\usepackage[numbers]{natbib}
\usepackage[T1]{fontenc}
\usepackage[all]{xy}
\usepackage{enumerate}
\usepackage{comment}
\usepackage[british]{babel}
\usepackage{a4wide}
\usepackage[sans]{dsfont}
\usepackage[mathscr]{euscript}
\usepackage{mathrsfs}
\usepackage{latexsym}

\newtheorem{theorem}{Theorem}[section]

\newtheorem{lemma}{Lemma}[section]
\newtheorem{proposition}{Proposition}[section]
\theoremstyle{definition}
\newtheorem{definition}{Definition}[section]
\theoremstyle{remark}
\newtheorem{remark}{Remark}[section]
\theoremstyle{remark}
\newtheorem{example}{Example}[section]
\theoremstyle{remark}
\newtheorem{assumption}{Assumption}[section]

\numberwithin{equation}{section} \makeatletter

\usepackage{array}
\usepackage{xcolor}
\usepackage{url}
\usepackage[colorlinks=true,linkcolor=blue,citecolor= red,bookmarksopen=true,urlcolor=blue]{hyperref}
\usepackage{graphicx}
\usepackage{enumerate} 
\usepackage{empheq}
\usepackage{bbm}
\usepackage[margin=1in]{geometry}

\newcommand{\probp}{\mathbb{P}}

	\newcommand{\rmd}{\mathrm{d}}
\newcommand{\rme}{\mathrm{e}}

\newcommand{\E}{\mathrm{E}}

\newcommand{\R}{\mathbb{R}}

\newcommand{\Var}{\mathrm{Var}}

\newcommand{\mcR}{\mathcal{R}}
\newcommand{\cL}{\mathrm{Law}_\probp}

\DeclareMathOperator*{\argmin}{arg\,min}
\DeclareMathOperator*{\argmax}{arg\,max}

\DeclareMathOperator{\Gr}{Gr}
\DeclareMathOperator{\essinf}{ess\,inf}
\DeclareMathOperator{\esssup}{ess\,sup}

\usepackage[nameinlink,noabbrev]{cleveref}
\crefname{assumption}{Assumption}{Assumptions}
\crefname{proposition}{Proposition}{Propositions}
\crefname{lemma}{Lemma}{Lemmas}
\crefname{corollary}{Corollary}{Corollaries}
\crefname{definition}{Definition}{Definitions}
\crefname{remark}{Remark}{Remarks}
\crefname{example}{Example}{Examples}
\crefname{theorem}{Theorem}{Theorems}
\crefname{section}{Section}{Sections}
\crefname{appendix}{Appendix}{Appendices}
\numberwithin{equation}{section}
\theoremstyle{definition}
\theoremstyle{remark}

\begin{document}

\title{Managing AI risk: an insurance perspective}
\author[1]{Ofelia Bonesini\thanks{\texttt{o.bonesini@lse.ac.uk}}
}
\author[2]{Alessandro Doldi\thanks{\texttt{alessandro.doldi@unimi.it}}}
\author[3]{Beatrice Ongarato\thanks{\texttt{beatrice.ongarato@tu-dresden.de}}}

\affil[1]{Department of Mathematics, London School of Economics and Political Science, London, UK}
\affil[2]{Department of Mathematics ``Federigo Enriques'', University of Milan, Milan, Italy}
\affil[3]{Institute of 
Mathematical Stochastics, TU Dresden, Dresden, Germany}

\date{\today}

\maketitle

\begin{abstract}
\noindent As artificial intelligence systems are increasingly being deployed in high-stakes settings, understanding how the risks associated with their use can be managed and transferred has become a key challenge. In this paper, we propose an insurance-theoretic framework for addressing AI risk through a Stackelberg game between an insurer and an insured agent. Both agents assess the risk carried by AI-dependent losses through convex risk measures. We establish general conditions for the existence of equilibria. We then apply our framework to an explicit model. For such a model, we explicitly characterize the optimal insurance coverage and operational choices. In addition, we  examine how insurance and operational decisions shape the resulting  arrangements through numerical examples.
\end{abstract}



\section{Introduction}\label{sec:introduction}

Deploying artificial intelligence (AI) to automate processes offers opportunities for productivity gains, but also exposes organizations to new sources of uncertainty and financial risk. AI errors, including inaccurate predictions and generative AI hallucinations, can affect business decisions and give rise to financial losses or liability claims. Recent cases illustrate these risks. In \emph{Moffatt v. Air Canada} (2024), the airline was held liable for incorrect information provided by its customer-service chatbot \cite{Moffatt2024}. In 2025, Deloitte Australia agreed to refund part of a government contract after an AI-assisted report was found to contain fabricated references and other inaccuracies \cite{DeloitteAustralia2025}. Moreover, when AI systems are used at scale, similar errors may affect numerous decisions, potentially amplifying aggregate losses.

AI insurance can be examined from two perspectives: that of the AI system providers and that of the organizations using these systems. In this paper, we focus on the latter, treating these organizations as the insured parties.
The risk exposure of an organization depends both on the scale of AI usage and on the measures adopted to mitigate its risks. We distinguish between two forms of risk mitigation: \emph{design controls}, concerning the configuration, validation, and integration of the AI system (e.g., application-specific testing and safeguards), and \emph{operational oversight}, concerning the supervision of its use (e.g., output monitoring, human review, and error correction). The organization thus faces a trade-off between the benefits of AI deployment, the costs of risk mitigation, and the financial consequences of potential failures.

A central feature of AI risk is that the same activities that generate productivity gains can also increase exposure to losses. When the same AI system is used across multiple processes, a recurring error can generate a greater aggregate loss. We distinguish between \emph{ordinary losses}, arising from relatively localized failures, and \emph{systemic losses}, resulting from the repeated or widespread consequences of a common failure.
Both the probability and severity of these losses may depend on the scale of AI deployment and on the risk mitigation measures adopted.

These questions are increasingly relevant as specific AI insurance products emerge. Munich Re offers solutions that cover the financial consequences of AI errors, including business interruption and legal damages~\cite{MunichReAiSure}, while Armilla AI and Chaucer have developed dedicated liability coverage for AI failures, including erroneous results and model drift \cite{ChaucerArmilla2025}. 
Beyond risk transfer, insurance can also encourage safer AI practices through pricing incentives and risk management requirements, as discussed in \cite{SzpruchEtAl2026}.
Our main question is how insurance pricing and coverage affect the operational decisions that determine the underlying risk exposure. To address this question, we formulate a Stackelberg game in which a monopolistic insurer sets the pricing terms for proportional coverage, while the insured subsequently chooses the scale of AI usage, 
investment in design controls and operational oversight, and the fraction of each loss component to insure. For the sake of simplicity, we consider a single insurance period, with both agents assessing their end-of-period financial positions ex ante through convex monetary risk measures.

Our analysis builds on the literature on insurance and risk prevention. The seminal work by \cite{EhrlichBecker1972} distinguishes self-protection, i.e., efforts that reduce loss probability, from self-insurance, i.e., efforts that reduce loss severity, establishing their relationship with market insurance. A particularly close contribution is \cite{BensalemEtAl2020}, who study a Stackelberg insurance game in which the insurer sets safety loadings and the insured chooses proportional coverage and prevention effort under coherent risk measures. Their framework considers loss distributions ordered by first-order stochastic dominance as prevention increases. Our approach retains this strategic structure, but allows for multidimensional operational 
decisions and multiple loss components, without imposing stochastic ordering. Moreover, we consider convex monetary risk measures without requiring positive homogeneity. 
Related contributions include \cite{ChenZhangZhu2026}, who study the interplay between self-protection and insurance demand within a time-inconsistent mean–variance framework, taking the insurer's safety loading as given, and \cite{HuDhaeneZhang2026}, who consider a mean--variance Stackelberg insurance game in which the insurer contributes to prevention costs.

The interaction between insurance and risk mitigation has also been studied in the cyber insurance literature. In particular, \cite{ZellerScherer2023} consider a Stackelberg game in which the insurer prices insurance coverage and risk mitigation services, distinguishing between pre-incident and post-incident measures. Other studies examine insurance and protection in interconnected networks, see e.g. \cite{hernandez2026cyber}. Although cyber and AI risks share certain features, such as limited historical loss data and rapidly evolving risk profiles, AI losses can also arise from incorrect outputs during normal system use, without any malicious attack.

Recent studies have examined the relationship between AI risk management and insurance. In \cite{bertsimas2021algorithmic}, the authors investigate how operational choices in machine learning models affect tail risk, measured through Conditional Value-at-Risk, and study insurance contracts that incentivize risk-aware operational decisions. The work \cite{Zhu2026} studies the underwriting and design of contracts for agentic AI, incorporating governance incentives and insurability constraints. 
Our approach complements these contributions by focusing on the strategic interaction between insurance pricing and endogenous risk exposure.
In a parallel line of research, in \cite{YanEtAl2026} the authors develop a continuous-time framework for optimal AI delegation and human oversight in the presence of cascading AI failures, without incorporating insurance.

Although strongly motivated by AI insurance, our theoretical analysis applies to a general class of Stackelberg insurance games with decision-dependent joint loss distributions and convex monetary risk measures. Under suitable regularity conditions, we establish the existence of optimistic equilibria even when the insured's optimal response is not unique. For the pessimistic formulation, a counterexample shows that existence may fail, and we provide reasonable sufficient conditions that restore it.

We then specialize the general framework to an AI insurance model with ordinary and systemic Bernoulli losses and separate safety loadings. For this specification, we 
explicitly characterize equilibrium decisions and investigate how insurance affects AI deployment and risk mitigation. In particular, we illustrate how insurance may encourage greater AI usage and, thereby, increase systemic exposure.

\paragraph{Structure of the paper.}
The remainder of the paper is organized as follows. \cref{sec:main results} develops the general Stackelberg insurance framework and establishes equilibrium existence 
results. 
\cref{sec: explicitely solvable example} specializes the framework to an explicitly solvable AI insurance model and investigates the interplay between insurance and operational decisions through comparative statics and numerical examples. 
The technical proofs and auxiliary results are collected in the Appendix.

\section{General framework and equilibrium existence} \label{sec:main results}

\subsection{Setup}
We let $(\Omega,\mathcal F,\probp)$ be an atomless probability space, and write $L^p=L^p(\Omega,\mathcal F,\probp)$ for the usual Lebesgue spaces of (equivalence classes of) random variables.
For $i\in\{B,S\}$, where $B$ and $S$ denote the insurance buyer and seller, respectively, we consider a convex risk measure $$\rho_i:L^\infty\to\R$$ i.e. a  functional satisfying the following axioms: \emph{normalization} ($\rho_i(0)=0$);
\emph{monotonicity} ($X\le Y$ a.s. implies $\rho_i(X)\ge\rho_i(Y)$);
\emph{cash additivity} ($\rho_i(X+m)=\rho_i(X)-m$ for every $X\in L^\infty, m\in\R$);
\emph{convexity} of $\rho_i$ as a functional on $L^\infty$. It is a standard fact that a functional $\rho$ satisfying normalization, monotonicity and cash additivity is finite valued on $L^\infty$ and is Lipschitz continuous w.r.t. $||\cdot||_\infty$. 
We follow here the conventions of \cite{FollmerSchied2}, which we use as main reference for the topic of risk measures, where the random variable $X$ stands for a profit-and-loss profile. Negative values of $X$ are considered to be losses, and $\rho(X)\leq 0$ stands for the fact that the risky position $X$ is acceptable under the risk assessment given by the risk measure $\rho$. Compared to the usual insurance literature, where losses are modelled as positive outcomes, a change in sign is needed: if we are given a loss $L$ expressed in the usual conventions in insurance, its riskiness through the risk measure $\rho$ shall then be evaluated as $\rho(-L)$.

We let $\Theta,K$ be nonempty sets representing the admissible pricing decisions of the insurance seller and the operational decisions of the insurance buyer, respectively. 
Let $N\ge1$, and put $\mathcal{A}=[0,1]^N$. We specify bounded non-negative losses $L_k(x)\in L^\infty$ for each $x\in K$, an operating cost minus benefit $c:K\to\R$, and a deterministic premium $\Pi:\Theta\times K\times \mathcal{A}\to\R$.
The coordinate $\alpha_k$ is the insured share in loss type $k\in \{1,\dots,N\}$; the retained share is then $1-\alpha_k$. We define the aggregated retained and insured shares as, respectively, $R=R(x,\alpha)$ and $I=I(x,\alpha)$:
\begin{equation}\label{eq:positions}
R(x,\alpha)=\sum_{k=1}^N(1-\alpha_k)L_k(x),
\qquad
I(x,\alpha)=\sum_{k=1}^N\alpha_k L_k(x).
\end{equation}
Both agents minimize the monetary risk of their respective net payoffs, in the risk measures' convention on signs for profits and losses. Thus, the buyer's net payoff is $-R(x,\alpha)-c(x)-\Pi(\theta,x,\alpha)$; the insurer's net payoff is $\Pi(\theta,x,\alpha)-I(x,\alpha)$. Since $c$ and $\Pi$ are deterministic at each decision pair, cash additivity gives 
$\rho_B(-R(x,\alpha)-c(x)-\Pi(\theta,x,\alpha))=c(x)+\Pi(\theta,x,\alpha)+\rho_B(-R(x,\alpha))$
and $\rho_S\bigl(\Pi(\theta,x,\alpha)-I(x,\alpha)\bigr)
=\rho_S(-I(x,\alpha))-\Pi(\theta,x,\alpha)$
so that the buyer's and the seller's risks are respectively given by
\begin{align}
  & C_B (\theta,x,\alpha):=c(x)+\Pi(\theta,x,\alpha)+\rho_B(-R(x,\alpha)) \label{eq:buyer-risk}\\
  & C_S(\theta,x,\alpha):=\rho_S(-I(x,\alpha))-\Pi(\theta,x,\alpha) \label{eq:insurer-risk}
\end{align}
The insurer minimizes $C_S$, subject to the buyer choosing a minimizer of $C_B$.
We adopt the standard optimistic (strong) and pessimistic (weak) Stackelberg conventions, under which the leader evaluates the most favourable and least favourable follower-optimal responses, respectively; see Leitmann (1978) \cite{Leitmann78} or Loridan and Morgan (1996) \cite{Loridan1996}.

\begin{definition}[Optimistic and pessimistic equilibria]\label{def:equilibrium}
 The \emph{buyer response correspondence} is given by
\begin{equation}\label{eq:responses}
\mcR(\theta)=\argmin_{(x,\alpha) \in K\times \mathcal{A}}C_B(\theta,x,\alpha),\quad \theta \in \Theta.
\end{equation}
An \emph{optimistic equilibrium} is a triple $(\theta^*,x^*,\alpha^*)\in\Theta\times K\times \mathcal{A}$ satisfying
\begin{equation}\label{eq:optimistic}
\theta^*\in\argmin_{\theta\in\Theta} \left(\inf_{(x,\alpha)\in\mcR(\theta)}C_S(\theta,x,\alpha)\right),\qquad
(x^*,\alpha^*)\in\argmin_{(x,\alpha)\in\mcR(\theta^*)}C_S(\theta^*,x,\alpha).
\end{equation}
A \emph{pessimistic equilibrium} is a triple $(\theta^*,x^*,\alpha^*)\in\Theta\times K\times \mathcal{A}$ satisfying
\begin{equation}\label{eq:pessimistic}
\theta^*\in\argmin_{\theta\in\Theta}\left(\sup_{(x,\alpha)\in\mcR(\theta)}C_S(\theta,x,\alpha)\right)\,\qquad
(x^*,\alpha^*)\in\argmax_{(x,\alpha)\in\mcR(\theta^*)}C_S(\theta^*,x,\alpha).
\end{equation}
\end{definition}

\begin{remark}
\label{remdedfstack}
$\,$
\begin{itemize}
    \item [(a)] Optimism selects the buyer optimum with the smallest insurer risk; pessimism on the contrary adopts a worst case approach from the point of view of the seller, who selects the one with largest insurer risk. Neither changes the buyer's objective. Optimism and pessimism are standard bilevel solution concepts, see Dempe (2002) \cite{Dempe02}.
    \item[(b)] If $\mcR(\theta)$ is a singleton for every $\theta\in \Theta$, or equivalently there exists a function $r:\Theta\to K\times \mathcal{A}$ such that $\mcR(\theta)=\{r(\theta)\}$ on $\Theta$, the pessimistic and optimistic equilibria agree:
\begin{equation}\label{eq:unique-equilibrium}
(x^*,\alpha^*)=r(\theta^*),\qquad
\theta^*\in\argmin_{\theta \in \Theta} C_S(\theta,r(\theta)).
\end{equation}
\item[(c)] The insurer optimizes over its own decision $\theta$ and anticipates the buyer's optimization; they will not choose $(x,\alpha)$ freely outside $\mcR(\theta)$.
\item[(d)] For the monetary utility $U_S(W)=-\rho_S(W)$, the risk-minimization problem can be turned into an equivalent utility-maximization formulation, and both give exactly the same choices.
\end{itemize}
\end{remark}
For the Stackelberg game,  for every $\theta \in \Theta$, the two leader problems are 
\begin{equation}\label{eq:leader-risk-problems}
\begin{aligned}
\text{Optimistic:}\quad&\inf_{\theta\in\Theta}\ \inf_{(x,\alpha)\in\mcR(\theta)}
\rho_S\bigl(\Pi(\theta,x,\alpha)-I(x,\alpha)\bigr),\\
\text{Pessimistic:}\quad&\inf_{\theta\in\Theta}\ \sup_{(x,\alpha)\in\mcR(\theta)}
\rho_S\bigl(\Pi(\theta,x,\alpha)-I(x,\alpha)\bigr).
\end{aligned}
\end{equation}
When $\mcR(\theta)$ is a singleton for every $\theta\in\Theta$, in the notation of \cref{remdedfstack} item (b), both the problems in \eqref{eq:leader-risk-problems} reduce to
\begin{equation}\label{eq:unique-risk-problem}
\min_{\theta\in\Theta}\rho_S\bigl(\Pi(\theta,r(\theta))-I(r(\theta))\bigr).
\end{equation}

\subsubsection{Formulating equilibria with strategies}
    The equilibria we introduced in \cref{def:equilibrium} can be equivalently formulated using follower strategies. A \emph{follower strategy}  is a map $s:\Theta\rightarrow K\times \mathcal{A}$. It models the fact that the buyer\slash follower, once a $\theta\in\Theta$ is given by the choice of the leader\slash seller, chooses themselves among the alternatives in $K\times \mathcal{A}$. For the sake of simplicity, we assume that, for every $\theta\in\Theta$, $\mcR(\theta)\neq \emptyset$ and that $C_S(\theta,\cdot)$ attains a minimum and a maximum over $\mcR(\theta)$. We stress that this will be precisely the case under  \cref{ass:game} below\footnote{For the verification, see the proof of \cref{thm:existence}.}.

    An \emph{optimistic equilibrium in strategy}  is a pair $(\theta^*,s^*)$ consisting of a $\theta^* \in \Theta$ and a strategy $s^*$ such that
    \begin{equation}\label{eq:stratopt}
    \begin{cases} s^*(\theta)\in\argmin_{(x,\alpha)\in\mcR(\theta)}C_S(\theta,x,\alpha) &\text{ for every }\theta \in \Theta\\
        C_S(\theta^*,s^*(\theta^*))\le C_S(\theta,s^*(\theta))&\text{ for every }\theta\in\Theta.
    \end{cases}
    \end{equation}

 A \emph{pessimistic equilibrium in strategy} is defined analogously: a pair $(\theta^*,s^*)$ consisting of a $\theta^* \in \Theta$ and a strategy $s^*$ such that
 \begin{equation}\label{eq:stratpes}
    \begin{cases} s^*(\theta)\in\argmax_{(x,\alpha)\in\mcR(\theta)}C_S(\theta,x,\alpha) &\text{ for every }\theta \in \Theta \\
        C_S(\theta^*,s^*(\theta^*))\le C_S(\theta,s^*(\theta))&\text{ for every }\theta\in\Theta.
    \end{cases}
    \end{equation}
 Note that in both cases, in particular, the strategy in an equilibrium is pointwise optimal for the follower in that  $s(\theta)\in\mcR(\theta)$ for every $\theta\in \Theta$: the choice $s(\theta)$ falls into the set of minimizers for the risk of the follower.

\begin{proposition}\label{prop:equivalence}
Suppose that, for every $\theta\in\Theta$, $\mcR(\theta)\neq \emptyset$ and that $C_S(\theta,\cdot)$ attains a minimum and a maximum over $\mcR(\theta)$. Then an optimistic equilibrium $(\theta^*,x^*,\alpha^*)$ yields an equilibrium in strategies by taking any strategy $s^*$ such that 
\begin{equation}\label{fromopttostrat}
    s^*(\theta^*)=(x^*,\alpha^*)\quad \text{ and }\quad s^*(\theta)\in\argmin_{(x,\alpha)\in \mcR(\theta)}C_S(\theta,x,\alpha)\, \quad \text{ for all }\theta\in\Theta,
\end{equation}
while an optimistic equilibrium in strategy $(\theta^*,s^*)$ yields an optimistic equilibrium $(\theta^*,x^*,\alpha^*)$ via $(x^*,\alpha^*):=s^*(\theta^*)$.
The analogous statement holds for pessimistic equilibria, with $\argmax$ replacing $\argmin$ in \eqref{fromopttostrat}.
\end{proposition}
\begin{proof}
Let \((\theta^*,x^*,\alpha^*)\) be an optimistic equilibrium. By the inner optimality condition in \eqref{eq:optimistic}, its outcome belongs to the required minimizing set at \(\theta^*\). At every other \(\theta\), that minimizing set is nonempty by hypothesis. Thus a function \(s^*\) with the stated properties exists. For every \(\theta\in\Theta\), \eqref{eq:optimistic} gives
\[
C_S(\theta^*,s^*(\theta^*))=\min_{(x,\alpha)\in\mathcal R(\theta^*)}
 C_S(\theta^*,x,\alpha)\le
\min_{(x,\alpha)\in\mathcal R(\theta)}
 C_S(\theta,x,\alpha)
=C_S(\theta,s^*(\theta)).
\]
Together with the defining selection property of \(s^*\), this proves \eqref{eq:stratopt}.
Conversely, suppose \((\theta^*,s^*)\) satisfies \eqref{eq:stratopt} and set \((x^*,\alpha^*)=s^*(\theta^*)\). The first condition of \eqref{eq:stratopt} gives
$$
(x^*,\alpha^*)\in
\argmin_{(x,\alpha)\in\mathcal R(\theta^*)}
C_S(\theta^*,x,\alpha).
$$
Moreover, for every \(\theta\in\Theta\), both conditions of \eqref{eq:stratopt} imply
\[
\min_{(x,\alpha)\in\mathcal R(\theta^*)}C_S(\theta^*,x,\alpha)
=
C_S(\theta^*,s^*(\theta^*))
\le C_S(\theta,s^*(\theta))
=
\min_{(x,\alpha)\in\mathcal R(\theta)}C_S(\theta,x,\alpha).
\]
Thus the conditions \eqref{eq:optimistic} are satisfied for $(\theta^*,x^*,\alpha^*)$. The pessimistic equilibrium case is analogous.
 \end{proof}

\subsection{Existence theorems}
We consider the following rather mild regularity conditions.
\begin{assumption}\label{ass:game}
$\,$

\begin{enumerate}
\item For $i\in\{B,S\}$, the risk measure $\rho_i$ is law invariant ($\cL(X)=\cL(Y)$ implies $\rho_i(X)=\rho_i(Y)$) and has the Lebesgue property ($X_n\to_n X$ a.s. and  $\sup_n\|X_n\|_\infty<\infty$ imply $\rho_i(X_n)\to_n\rho_i(X)$)
\item The sets $\Theta$ and $K$ are nonempty, compact metric spaces. The functions $c:K\to\R$ and $\Pi:\Theta\times K\times \mathcal{A}\to\R$ are continuous.
\item The joint loss law is a bounded  and weakly continuous function of $x$, namely $\sup_{x\in K} ||L_k(x)||_\infty<+\infty$ for every $k=1,\dots,N$ and 
$x_n\to_n x$ implies $\cL(L(x_n))\Longrightarrow_n\cL(L(x))$
where $\Longrightarrow_n$ denotes weak convergence for probability measures on $\R^N$. 
\end{enumerate}
\end{assumption}

\subsubsection{Optimistic case}
We can now state our first theoretical contribution. We use existence arguments for optimistic bilevel optimization adapted to the present insurance model. The required continuity of the risk objectives follows from the Lebesgue property and weak continuity of the uniformly bounded joint loss laws. We mention that Theorem 5.2 in \cite{Dempe02} is a classical finite-dimensional optimistic counterpart of our \cref{thm:existence}.

\begin{theorem}[Existence of optimistic equilibria]\label{thm:existence}
Suppose that \cref{ass:game} holds.
 Then an optimistic equilibrium exists. Suppose, in addition, that the insurer is indifferent among all buyer optima at each loading factor:
\begin{equation}\label{eq:payoff-invariance}
C_S(\theta,x,\alpha)=C_S(\theta,\widetilde x,\widetilde \alpha)
\quad\text{for all }(x,\alpha),(\widetilde x,\widetilde \alpha)\in\mcR(\theta), \text{  for all }\theta\in\Theta.
\end{equation}
Then optimistic and pessimistic equilibria coincide, and in particular also a pessimistic equilibrium exists. The property \eqref{eq:payoff-invariance} holds in particular 
if $\mcR(\theta)$ is a singleton for every $\theta\in \Theta$.
\end{theorem}
\begin{proof}
We first show that the buyer value $\theta \mapsto v(\theta)=\inf_{(x,\alpha) \in K\times \mathcal{A}} C_B(\theta,x,\alpha)$ is continuous, and $\mcR$ is nonempty, compact-valued, and upper hemicontinuous correspondence. Indeed,  $C_B,C_S$ are continuous by \cref{prop:continuous}. Since $K\times \mathcal{A}$ is nonempty and compact, we can apply \cref{thm:berge}, which yields exactly the desired properties.

We now show that the graph $\Gr(\mcR)=\{(\theta,x,\alpha):(x,\alpha)\in\mcR(\theta)\}$ is compact. To see this, suppose $(\theta_n,x_n,\alpha^n)\to(\theta,x,\alpha)$ with $(x_n,\alpha^n)\in\mcR(\theta_n)$. Continuity of $C_B$ and $v$ (Step 1), together with optimality of $(x_n,\alpha^n)$, give
\[
C_B(\theta,x,\alpha)=\lim_nC_B(\theta_n,x_n,\alpha^n)=\lim_nv(\theta_n)=v(\theta).
\]
Thus, $(x,\alpha)\in\mcR(\theta)$.  The graph is then closed in the compact space $\Theta\times K\times \mathcal{A}$. 

We now argue existence of optimistic equilibria.
Observe that a minimizing sequence for the continuous function $C_S$ on $\Gr(\mcR)$ has a convergent subsequence. Its limit remains in the graph (Step 2) and attains the infimum, by continuity of $C_S$. Any optimum $(\theta^*,x^*,\alpha^*)\in\Gr(\mcR)$ satisfies \eqref{eq:optimistic}, and is an optimistic equilibrium by definition. We note that, to be more precise, the equilibria are exactly $\argmin_{(\theta,x,\alpha)\in\Gr(\mcR)}C_S(\theta,x,\alpha)$, nonempty and compact (closed level set of the continuous function $C_S$, in the compact graph $\Gr(\mcR)$).

If, finally, \eqref{eq:payoff-invariance} holds, from \eqref{eq:optimistic} and \eqref{eq:pessimistic} it is clear that optimistic and pessimistic equilibria coincide. We showed existence of optimistic equilibria in the previous steps, and this concludes the proof.

\end{proof}

\subsubsection{Pessimistic case}

\begin{proposition}\label{prop:pess-lsc}
Under Assumption \ref{ass:game} the function
$$\theta \mapsto Q^{\mathrm{pes}}(\theta):=\sup_{(x,\alpha)\in\mcR(\theta)}C_S(\theta,x,\alpha)$$
is upper semicontinuous and in general needs not attain a minimum. 
\end{proposition}
\begin{proof}
Let $\theta_n\to_n\theta$, and choose $(x_n,\alpha^n)\in\argmax_{(x,\alpha)\in\mcR(\theta_n)}C_S(\theta_n,x,\alpha)$.  Along a subsequence realizing $\limsup_nQ^{\mathrm{pes}}(\theta_n)$, take a further subsequence with $(x_n,\alpha^n)\to (\tilde x, \tilde \alpha)$ for some $(\tilde x, \tilde \alpha)\in K\times \mathcal{A}$. Closedness of $\Gr(\mcR)$ (see the proof of \cref{thm:existence}) gives $(\tilde x, \tilde \alpha)\in\mcR(\theta)$, and consequently
\begin{equation}\label{eq:pess-liminf}
\limsup_nQ^{\mathrm{pes}}(\theta_n)=C_S(\theta,\tilde x,\tilde \alpha)\le Q^{\mathrm{pes}}(\theta).
\end{equation}
\cref{ex:pessimistic} below proves that maximization may nevertheless fail to attain its infimum.
\end{proof}

\begin{example}[Pessimistic nonattainment]
\label{ex:pessimistic}
Take $\Omega=[0,1]$ with Lebesgue probability, 
$\Theta=\mathcal{A}=[0,1]$, $K=\{0\}$, $N=1$, and
\[
L_1=2\mathbbm{1}_{[0,1/2]},\qquad c=0.
\]
We consider the risk measures
\[
\rho_B(X)=\sup_{\substack{0\leq Z\leq 2\\ \E[Z]=1}}
\{-\E[ZX]\},
\qquad \rho_S(X)=-\E[X].
\]
Both risk measures are normalized, convex, decreasing, 
cash additive and law invariant. They also satisfy the 
Lebesgue property. For leader choice $\theta\in[0,1]$, let
\[
\Pi(\theta,\alpha)=(1+\theta)\alpha\E[L_1]
=(1+\theta)\alpha.
\]
The premium is computed according to the expected value 
principle and is zero when $\alpha=0$. All the conditions 
of \cref{ass:game} hold: the decision sets are compact, 
the premium is continuous and the loss law is constant.

Since $\rho_B(-L_1)=2$ and $\rho_S(-L_1)=1$, 
direct computation yields
\[
C_B(\theta,\alpha)=2+(\theta-1)\alpha,\qquad
C_S(\theta,\alpha)=-\theta\alpha,
\]
where we omit the fixed operational decision $x=0$.
Consequently,
\[
\mcR(\theta)=
\begin{cases}
\{1\},&\theta<1,\\
[0,1],&\theta=1,
\end{cases}
\qquad
\sup_{\alpha\in\mcR(\theta)}C_S(\theta,\alpha)=
\begin{cases}
-\theta,&\theta<1,\\
0,&\theta=1.
\end{cases}
\]
At $\theta=1$ the worst response is $\alpha=0$, 
while for $\theta<1$ the unique response is $\alpha=1$.
Thus
\[
\inf_{\theta\in\Theta}
\sup_{\alpha\in\mcR(\theta)}C_S(\theta,\alpha)=-1
\]
is approached as $\theta\uparrow 1$ and never attained. 
Here, no pessimistic equilibrium exists.

In contrast, the unique optimistic equilibrium is
$(\theta^*,x^*,\alpha^*)=(1,0,1)$.
Lower hemicontinuity fails at $\theta=1$: the relatively 
open set $[0,1/2)$ meets $\mcR(1)$ and no $\mcR(\theta)$ 
with $\theta<1$. This is precisely the missing hypothesis 
in \cref{thm:pessimistic} below on existence of 
pessimistic equilibria.
\end{example}

\begin{theorem}[Existence of pessimistic equilibria]\label{thm:pessimistic}
Under  \cref{ass:game}, suppose additionally that the correspondence $\mcR$ is lower hemicontinuous. Then a pessimistic equilibrium exists.
\end{theorem}

\begin{proof}
The first part of the proof of \cref{thm:existence} gives upper hemicontinuity of $\mcR$. The added hypothesis makes now $\mcR$ continuous. A second application of \cref{thm:berge}, now to $C_S$ and the  correspondence $\mcR$, shows that the map $\theta \mapsto \sup_{(x,\alpha)\in\mcR(\theta)}C_S(\theta,x,\alpha)$ is actually continuous, not just upper hemicontinuous, so that it attains a minimum $\theta^*$. Since $\mcR(\theta^*)$ is compact (proof of \cref{thm:existence}), there exists $(x^*,\alpha^*)\in\argmax_{(x,\alpha)\in\mcR(\theta^*)}C_S(\theta^*,x,\alpha)$. By \eqref{eq:pessimistic}, $(\theta^*,x^*,\alpha^*)$ is a pessimistic equilibrium.
\end{proof}

\section{An explicitly solvable example}\label{sec: explicitely solvable example}

We now specialize the framework of  \cref{sec:main results} to an AI insurance model, with $N=2$ loss components. In particular, $k=1$ denotes ordinary losses and $k=2$ systemic losses. Losses, costs, premium and risk measures are chosen so that the buyer's response and the insurer's optimal pricing can be computed in closed form. This allows us to study how insurance affects deployment, design controls and operational oversight, and to illustrate the results numerically.

\subsection{Specification of the model}\label{ss:ex-specification}

\paragraph{Decisions.} The operational choice $x=(u,d,e)$ and the insurer's loadings $\theta=(\theta_1,\theta_2)$ range over the boxes
\begin{equation}\label{eq:ex-K}
    K=[\underline u,\overline u]\times[\underline d,\overline d]\times[\underline e,\overline e],
    \qquad
    \Theta=[0,\overline\theta_1]\times[0,\overline\theta_2],
\end{equation}
where $1\leq\underline u<\overline u$, $0\le\underline d<\overline d$, $0\le\underline e<\overline e$ and $\overline\theta_k>0$. Recall that $d$ measures design controls, which concern how the AI system is configured, validated and integrated before use (e.g. application-specific testing, data validation and safeguards restricting its outputs), while $e$ measures operational oversight, which concerns the supervision of the system during use (e.g. output monitoring, human review of AI-assisted decisions and error correction). Both controls measure how intensively the organization invests in costly risk-mitigation measures, so we assume those are nonnegative. A positive lower bound on either control represents a minimum level that the organization is required to maintain. The operating cost net of the benefits of deployment is
\begin{equation}\label{eq:ex-cost}
    c(x)=A_Dd+A_Ee-b\log u,
\end{equation}
with $A_D,A_E,b>0$. Thus $A_D,A_E$ are the unit costs of the two controls, and the benefit of deployment is increasing and concave in $u$.

\begin{remark}
    We notice that the only condition actually needed is $u>0$ as a value $b\log u<0$ for $u<1$ is harmless, and replacing $\log u$ by $\log(u/u_0)$ for a reference scale $u_0>0$ would only add a constant to $c$.
\end{remark}

\paragraph{Losses.} 
We specify the behaviour of the losses by first prescribing how their expectations are affected by the operational controls.
In particular, in mathematical terms we have
\begin{equation}\label{eq:ex-means}
    m_1(u,d,e)=c_1u\,\rme^{-a_1d-b_1e},\qquad
    m_2(u,d,e)=u^\nu\bigl(\lambda+c_2\,\rme^{-a_2d-b_2e}\bigr),
\end{equation}
where all coefficients are strictly positive and $\nu>1$. Ordinary expected losses grow proportionally with deployment, while systemic expected losses grow more than proportionally, reflecting the replication of a common failure across a larger number of decisions. The term $\lambda u^\nu$ cannot be reduced by $d$ or $e$: it can only be reduced by limiting deployment. The activity elasticities of $m_1$ and $m_2$ are $1$ and $\nu$, respectively, and the semi-elasticities of the mitigable part of $m_2$ with respect to $d,e$ are $a_2,b_2$; because of the nonmitigable part, those of $m_2$ itself are strictly smaller than $a_2,b_2$.

Let $V_1,V_2$ be independent random variables, uniformly distributed on $(0,1)$. They exist since $(\Omega,\mathcal F,\probp)$ is atomless. For fixed constants $\Gamma_1,\Gamma_2>0$ we set
\begin{equation}\label{eq:ex-bernoulli}
    L_k(x)=\ell_k(x)\mathbbm 1_{\{V_k\le q_k(x)\}},\qquad
    \ell_k(x)=m_k(x)+\Gamma_k,\qquad
    q_k(x)=\frac{m_k(x)}{m_k(x)+\Gamma_k},\qquad k=1,2.
\end{equation}
Then $0<q_k(x)<1$, $\E[L_k(x)]=m_k(x)$, and
\begin{equation}\label{eq:ex-var}
    \Var(L_k(x))=q_k(x)\ell_k(x)^2-m_k(x)^2=\Gamma_km_k(x).
\end{equation}
Recall that $q_k(x)$ is the probability that a claim of type $k$ occurs, $\ell_k(x)$ is the severity of the corresponding loss, and $m_k(x)=q_k(x)\ell_k(x)$ is the resulting expected loss. The constant $\Gamma_k$ is the gap between the claim amount and the expected loss, $\Gamma_k=\ell_k(x)-m_k(x)$. It therefore governs the dispersion of the loss, since $\Var(L_k(x))=\Gamma_k m_k(x)$. %
The two loss components are independent for every fixed $x$. The word systemic is used here to refer to the scale of the consequences of a common failure, not to dependence across organizations.

\paragraph{Premium and risk measures.} The insurer prices each component by an expected value principle with loading $\theta_k$:
\begin{equation}\label{eq:ex-premium}
\Pi(\theta,x,\alpha)=\sum_{k=1}^2(1+\theta_k)\alpha_km_k(x).
\end{equation}
The premium thus depends on the expected losses induced by the operational choice. 
We assume that the buyer's operational decisions, or at least the risk profile they produce, are observable and verifiable by the insurer, so that the premium reflects the risk exposure induced by these decisions. Hence, moral hazard in the informational sense is excluded. Nevertheless, insurance may give rise to moral hazard in a broader behavioural sense, by inducing the buyer to take on greater risk. We investigate this effect in \cref{ss:ex-amplification}.
Both agents use monotone mean--variance risk measures \cite{MaccheroniEtAl2009}, written in the convention of \cref{sec:main results}.

For $\gamma>0$ and $X\in L^\infty$,
\begin{equation}\label{eq:ex-risk}
\rho_\gamma(X)=\sup\left\{-\E[ZX]-\frac{\E[Z^2]-1}{2\gamma}\,:\,Z\in L^2,\ Z\ge0,\ \E[Z]=1\right\},
\qquad \rho_B=\rho_{\gamma_B},\quad \rho_S=\rho_{\gamma_S}.
\end{equation}
The parameter $\gamma_i$ measures the risk aversion of agent $i\in\{B,S\}$: since the penalty in \eqref{eq:ex-risk} decreases with $\gamma$, $\rho_\gamma(X)$ is nondecreasing in $\gamma$ for every fixed $X$. By \cref{lem:ex-risk} in the Appendix, $\rho_\gamma$ is a law invariant convex risk measure with the Lebesgue property.

\begin{lemma}\label{lem:ex-mv}
Let $Y\in L^\infty$ satisfy $\gamma(\E[Y]-\essinf Y)\le1$. Then
\[
\rho_\gamma(-Y)=\E[Y]+\frac\gamma2\Var(Y),
\]
and the supremum in \eqref{eq:ex-risk} is uniquely attained at $Z^*=1+\gamma(Y-\E[Y])$.
\end{lemma}
\begin{proof}
The condition gives $Z^*\ge0$, and clearly $\E[Z^*]=1$. For every admissible $Z$, completing the square yields
\[
\E[ZY]-\frac{\E[Z^2]-1}{2\gamma}=\E[Y]+\frac\gamma2\Var(Y)-\frac1{2\gamma}\E\bigl[(Z-Z^*)^2\bigr],
\]
which proves the claim.
\end{proof}

\begin{assumption}\label{eq:ex-small}
    We impose the following condition on the whole operational domain:
    \begin{equation*}
        \max\{\gamma_B,\gamma_S\}\,\max_{x\in K}\bigl\{m_1(x)+m_2(x)\bigr\}\le1.
    \end{equation*}
\end{assumption}

The retained and insured losses $R(x,\alpha)$ and $I(x,\alpha)$ in \eqref{eq:positions} have coefficients in $[0,1]$, hence expectations at most $m_1(x)+m_2(x)$, and essential infimum zero, since the event of no claim has positive probability. Thus \cref{eq:ex-small} allows us to apply \cref{lem:ex-mv}  to both agents at every feasible decision.  \cref{eq:ex-small} is sufficient, not necessary: in particular, it restricts the expected exposure relative to the agents' risk tolerance. By independence, $\Var(R(x,\alpha))=\sum_k(1-\alpha_k)^2\Gamma_km_k(x)$ and $\Var(I(x,\alpha))=\sum_k\alpha_k^2\Gamma_km_k(x)$. Substituting into \eqref{eq:buyer-risk} and \eqref{eq:insurer-risk} we obtain
\begin{align}
C_B(\theta,x,\alpha)&=\sum_{k=1}^2W_k(\theta_k,\alpha_k)\,m_k(x)+A_Dd+A_Ee-b\log u,\label{eq:ex-CB}\\
C_S(\theta,x,\alpha)&=\sum_{k=1}^2\left[\frac{\gamma_S\Gamma_k}{2}\alpha_k^2-\theta_k\alpha_k\right]m_k(x),\label{eq:ex-CS}
\end{align}
where
\begin{equation}\label{eq:ex-W}
    W_k(\theta_k,\alpha_k):=1+\theta_k\alpha_k+\frac{\gamma_B\Gamma_k}{2}(1-\alpha_k)^2.
\end{equation}
\begin{remark}\label{rem:ex-Wcost}
By \eqref{eq:ex-CB}, the part of the buyer's risk due to loss $k$ is $W_k\,m_k(x)$. Hence $W_k$ is the buyer's cost per unit of expected loss of type $k$, given the contract:
\[
W_k=\underbrace{(1-\alpha_k)}_{\text{retained expected loss}}+\underbrace{(1+\theta_k)\alpha_k}_{\text{premium}}+\underbrace{\frac{\gamma_B\Gamma_k}{2}(1-\alpha_k)^2}_{\text{cost of retained risk}}.
\]
Since $C_B$ is linear in $m_k$, $W_k$ is also the saving obtained by reducing $m_k$ by one unit, so it plays the role of a risk-adjusted price of expected losses of type $k$. This interpretation relies on four features of the example: the variance is proportional to the mean, $\Var(L_k)=\Gamma_k m_k$; the premium is proportional to the mean; the risk measures reduce to mean--variance under \cref{eq:ex-small}; and the two loss components are independent, so that no covariance term links their costs.
\end{remark}

\begin{proposition}\label{prop:ex-assumptions}
The model \eqref{eq:ex-K}--\eqref{eq:ex-risk} satisfies \cref{ass:game}. In particular, an optimistic equilibrium exists by \cref{thm:existence}, even without \cref{eq:ex-small}.
\end{proposition}
\begin{proof}
Item 1 of \cref{ass:game} follows from \cref{lem:ex-risk}. The sets $\Theta$ and $K$ are compact boxes, and $c$ and $\Pi$ are continuous since $m_1,m_2$ are continuous on $K$, which yields item 2. For item 3, $0\le L_k(x)\le\max_{K}m_k+\Gamma_k$. If a sequence $\{x_n\}_n$ converges to $x$, as $n$ goes to $\infty$, then $\ell_k(x_n)\to\ell_k(x)$ and $q_k(x_n)\to q_k(x)$, so that $L_k(x_n)\to L_k(x)$ outside the null event $\{V_k=q_k(x)\}$. Finally, we conclude as almost sure convergence of $(L_1(x_n),L_2(x_n))$ implies weak convergence of the joint laws.
\end{proof}

\subsection{The buyer's optimal response}\label{ss:ex-buyer}
Since $K\times \mathcal{A}$ is a product of compact sets, minimizing $C_B(\theta,\cdot,\cdot)$ jointly is equivalent to first minimizing over $x$ at fixed $(\theta,\alpha)$, and then minimizing the resulting value over $\alpha$. This is equivalent to saying $(x^*,\alpha^*)\in\mcR(\theta)$ if and only if $\alpha^*$ minimizes $\alpha\mapsto\min_{x\in K}C_B(\theta,x,\alpha)$ and $x^*$ minimizes $C_B(\theta,\cdot,\alpha^*)$. Let us stress that this is just a property of optimization over a product set and does not introduce an additional move in the game.

\paragraph{Conditional operational choices.} Throughout, we set
\begin{equation}\label{eq:ex-omega}
    \omega=a_1b_2-a_2b_1,\qquad
    y_1=\frac{A_Db_2-A_Ea_2}{\omega},\qquad
    y_2=\frac{a_1A_E-b_1A_D}{\omega},\qquad
    y_0=\frac{b-y_1-\nu y_2}{\nu},
\end{equation}
and we make the following assumption.
\begin{assumption}\label{ass:ex-costs}
    The coefficients satisfy
    \begin{equation}\label{eq:ex-costorder}
        \frac{a_1}{b_1}<\frac{A_D}{A_E}<\frac{a_2}{b_2}
    \end{equation}
    and
    \begin{equation}\label{eq:ex-benefit}
        b>\frac{A_Db_2-A_Ea_2+\nu(a_1A_E-b_1A_D)}{\omega}.
    \end{equation}
\end{assumption}
Condition \eqref{eq:ex-costorder} implies $\omega<0$, $y_1>0$ and $y_2>0$, while \eqref{eq:ex-benefit} is equivalent to $y_0>0$. Equivalently, \eqref{eq:ex-costorder} reads $A_E/b_1<A_D/a_1$ and $A_D/a_2<A_E/b_2$. 

Furthermore, let us notice that condition \eqref{eq:ex-costorder} has a natural economic interpretation in terms of the relative cost-effectiveness of the two controls. Indeed, from \eqref{eq:ex-means}, we have
\[
    m_1(u,d+1/a_1,e) = \rme^{-1}m_1(u,d,e),\qquad
    m_1(u,d,e+1/b_1) = \rme^{-1}m_1(u,d,e).
\] Thus, $1/a_1$ and $1/b_1$ are the respective increases in $d$ and $e$ required to reduce $m_1$ by a factor $\rme$, holding all other decisions fixed. By \eqref{eq:ex-cost}, the corresponding costs are $A_D/a_1$ and $A_E/b_1$. The ratios $A_D/a_2$ and $A_E/b_2$ have an analogous interpretation for the mitigable part of $m_2$. Hence, condition \eqref{eq:ex-costorder} means that achieving a given proportional reduction in ordinary expected losses is less costly through operational oversight than through design controls, whereas the reverse holds for the mitigable part of systemic expected losses.

This distinction is consistent with the nature of the two loss components. Design controls aim to address the underlying sources of common failures before their consequences propagate across multiple decisions, while operational oversight is directed towards detecting and correcting localized, case-specific errors that may be difficult to anticipate at the design stage. Since both controls affect both loss components, however, these comparisons do not establish an overall ranking of the two controls, and their optimal levels must be determined jointly.

Fix $(\theta,\alpha)$ and write $W_k=W_k(\theta_k,\alpha_k)$. By \eqref{eq:ex-means}, $\partial_um_1=m_1/u$, $\partial_dm_1=-a_1m_1$, $\partial_em_1=-b_1m_1$, $\partial_um_2=\nu m_2/u$, $\partial_dm_2=-a_2c_2u^\nu\rme^{-a_2d-b_2e}$ and $\partial_em_2=-b_2c_2u^\nu\rme^{-a_2d-b_2e}$. At an interior point of $K$, the first-order conditions for \eqref{eq:ex-CB} read
\begin{align*}
a_1W_1m_1+a_2W_2c_2u^\nu\rme^{-a_2d-b_2e}&=A_D,\\
b_1W_1m_1+b_2W_2c_2u^\nu\rme^{-a_2d-b_2e}&=A_E,\\
W_1m_1+\nu W_2c_2u^\nu\rme^{-a_2d-b_2e}+\nu W_2\lambda u^\nu&=b.
\end{align*}
Solving this linear system in the three weighted terms gives
\begin{equation}\label{eq:ex-foc}
W_1m_1=y_1,\qquad W_2c_2u^\nu\rme^{-a_2d-b_2e}=y_2,\qquad W_2\lambda u^\nu=y_0.
\end{equation}
Hence the candidate optimal deployment is
\begin{equation}\label{eq:ex-u}
u(\theta,\alpha)=\left(\frac{y_0}{\lambda  W_2(\theta_2,\alpha_2)}\right)^{1/\nu},
\end{equation}
and, solving the two linear equations for $a_1d+b_1e$ and $a_2d+b_2e$, with $u=u(\theta,\alpha)$,
\begin{align}
d(\theta,\alpha)&=\frac1\omega\left[b_2\log\frac{c_1W_1(\theta_1,\alpha_1)u}{y_1}-b_1\log\frac{c_2W_2(\theta_2,\alpha_2)u^\nu}{y_2}\right],\label{eq:ex-d}\\
e(\theta,\alpha)&=\frac1\omega\left[a_1\log\frac{c_2W_2(\theta_2,\alpha_2)u^\nu}{y_2}-a_2\log\frac{c_1W_1(\theta_1,\alpha_1)u}{y_1}\right].\label{eq:ex-e}
\end{align}
The corresponding expected losses are
\begin{equation}\label{eq:ex-meanopt}
m_1(\theta,\alpha)=\frac{y_1}{W_1(\theta_1,\alpha_1)},\qquad
m_2(\theta,\alpha)=\frac{y_0+y_2}{W_2(\theta_2,\alpha_2)},
\end{equation}
where $m_2$ includes both its mitigable and its nonmitigable part. Since $W_2u^\nu=y_0/\lambda$, the aggregate systemic mitigation factor does not depend on $(\theta,\alpha)$:
\begin{equation}\label{eq:ex-mitigation}
a_2d(\theta,\alpha)+b_2e(\theta,\alpha)=\log\frac{c_2y_0}{\lambda y_2}.
\end{equation}

\begin{assumption}[Uniform operational interiority]\label{ass:ex-interior}
For every $(\theta,\alpha)\in\Theta\times \mathcal{A}$, the point
\[
\bigl(u(\theta,\alpha),d(\theta,\alpha),e(\theta,\alpha)\bigr)
\]
defined in \eqref{eq:ex-u}--\eqref{eq:ex-e} lies in the interior of $K$.
\end{assumption}
\cref{ass:ex-interior} concerns the operational box only. In particular, it does not require $\alpha_k\in(0,1)$ or interior loadings. It can be verified by explicit inequalities over the whole domain, see \cref{ss:ex-numerics}.

This assumption is made for the sake of treatability.
Nevertheless, analogous results could be obtained in a more relaxed setting, see \cref{rem:ex-boundary}.

\paragraph{Optimal coverage.}

In order to simplify the computation of the optimal coverage, in the following proposition we decompose the buyer's cost evaluated at the (unique) optimum for the operational controls.
Then, the first-order conditions in $\alpha$ reduce to minimizing each weight $W_k(\theta_k,\cdot)$ separately.

\begin{proposition}\label{prop:ex-conditional}
Suppose that \cref{eq:ex-small,ass:ex-costs,ass:ex-interior} hold. For every $(\theta,\alpha)\in\Theta\times \mathcal{A}$, the point given by \eqref{eq:ex-u}--\eqref{eq:ex-e} is the unique minimizer of $C_B(\theta,\cdot,\alpha)$ over $K$. Moreover,
\begin{equation}\label{eq:ex-value}
\min_{x\in K}C_B(\theta,x,\alpha)-\min_{x\in K}C_B(0,x,\mathbf 1)=y_1\log W_1(\theta_1,\alpha_1)+(y_0+y_2)\log W_2(\theta_2,\alpha_2),
\end{equation}
where $\mathbf 1=(1,1)$ denotes full coverage, at which $W_1=W_2=1$ for zero loadings.
\end{proposition}
\begin{proof}
    Set $s=\log u$, so that $K$ becomes the box $[\log\underline u,\log\overline u]\times[\underline d,\overline d]\times[\underline e,\overline e]$, and extend the right-hand side of \eqref{eq:ex-CB} to all $(s,d,e)\in\R^3$:
    \[
        C_B(\theta,x,\alpha)
        = W_1c_1\rme^{s-a_1d-b_1e}+W_2c_2\rme^{\nu s-a_2d-b_2e}+W_2\lambda\rme^{\nu s}+A_Dd+A_Ee-bs.
    \]
    For a direction $h=(h_s,h_d,h_e)$, its Hessian quadratic form is
    \[
        W_1m_1(h_s-a_1h_d-b_1h_e)^2+W_2c_2\rme^{\nu s-a_2d-b_2e}(\nu h_s-a_2h_d-b_2h_e)^2+W_2\lambda\rme^{\nu s}(\nu h_s)^2.
    \]
    All coefficients are strictly positive. If the form vanishes, then $h_s=0$, hence $a_1h_d+b_1h_e=a_2h_d+b_2h_e=0$, and $h_d=h_e=0$ since $\omega\ne0$. Thus the extension is strictly convex, and its unique stationary point, which exists by \eqref{eq:ex-foc} since $y_0,y_1,y_2>0$, is its unique global minimizer. By \cref{ass:ex-interior} this point lies in $K$, where the extension coincides with $C_B(\theta,\cdot,\alpha)$ by \cref{eq:ex-small}.

For \eqref{eq:ex-value}, denote by $x(\theta,\alpha)=(u,d,e)(\theta,\alpha)$ the minimizer just obtained, and by $\bar x=(\bar u,\bar d,\bar e)$ the minimizer for the reference contract $(0,\mathbf 1)$, at which $W_1=W_2=1$. Let
\[
\Delta\log u=\log u(\theta,\alpha)-\log\bar u,\qquad
\Delta d=d(\theta,\alpha)-\bar d,\qquad
\Delta e=e(\theta,\alpha)-\bar e
\]
be the changes in the optimal controls with respect to the reference contract. By \eqref{eq:ex-foc}, the weighted expected losses at the optimum sum to $y_0+y_1+y_2$ for every $(\theta,\alpha)$, so they cancel in the difference \eqref{eq:ex-value}, which therefore equals $A_D\Delta d+A_E\Delta e-b\,\Delta\log u$. Since $W_2u^\nu=y_0/\lambda$ does not depend on $(\theta,\alpha)$, the second logarithm in \eqref{eq:ex-d}--\eqref{eq:ex-e} is constant, and \eqref{eq:ex-u}--\eqref{eq:ex-e} give
\[
\Delta\log u=-\frac1\nu\log W_2,\qquad
\Delta d=\frac{b_2}{\omega}\left(\log W_1-\frac1\nu\log W_2\right),\qquad
\Delta e=-\frac{a_2}{\omega}\left(\log W_1-\frac1\nu\log W_2\right).
\]
Hence
\[
A_D\Delta d+A_E\Delta e-b\,\Delta\log u=y_1\left(\log W_1-\frac1\nu\log W_2\right)+\frac b\nu\log W_2
=y_1\log W_1+\frac{b-y_1}\nu\log W_2,
\]
by \eqref{eq:ex-omega}, and $(b-y_1)/\nu=y_0+y_2$ yields \eqref{eq:ex-value}.
\end{proof}

 Since $y_1,(y_0+y_2)>0$, by \eqref{eq:ex-value} the buyer chooses each $\alpha_k$ to minimize $W_k(\theta_k,\cdot)$ over $[0,1]$. As
\[
    \partial_{\alpha_k}W_k(\theta_k,\alpha_k)=\theta_k-\gamma_B\Gamma_k(1-\alpha_k),\qquad
\partial^2_{\alpha_k\alpha_k}W_k(\theta_k,\alpha_k)=\gamma_B\Gamma_k>0,
\]
the optimal insured share is unique and given by
\begin{equation}\label{eq:ex-alpha}
\alpha_k(\theta_k)=\left(1-\frac{\theta_k}{\gamma_B\Gamma_k}\right)^+,\qquad k=1,2.
\end{equation}
Full coverage is purchased only at $\theta_k=0$, partial coverage for $0<\theta_k<\gamma_B\Gamma_k$, and no coverage for $\theta_k\ge\gamma_B\Gamma_k$. On the purchase branch $0<\theta_k<\gamma_B\Gamma_k$,
\begin{equation}\label{eq:ex-alphastatics}
\frac{\rmd\alpha_k}{\rmd\theta_k}=-\frac1{\gamma_B\Gamma_k},\qquad
\frac{\partial\alpha_k}{\partial\gamma_B}=\frac{\theta_k}{\gamma_B^2\Gamma_k}>0,\qquad
\frac{\partial\alpha_k}{\partial\Gamma_k}=\frac{\theta_k}{\gamma_B\Gamma_k^2}>0,
\end{equation}
so that more risk averse buyers and more dispersed losses lead to higher coverage at a given loading. The demand for coverage of each component depends only on its own loading, and it does not depend on $\gamma_S$, which affects the equilibrium only through the insurer's pricing. Along the optimal coverage choice,
\begin{equation}\label{eq:ex-Wtheta}
W_k(\theta_k,\alpha_k(\theta_k))=
\begin{cases}
1+\theta_k-\dfrac{\theta_k^2}{2\gamma_B\Gamma_k},&0\le\theta_k<\gamma_B\Gamma_k,\\[.6em]
1+\frac{\gamma_B\Gamma_k}{2},&\theta_k\ge\gamma_B\Gamma_k,
\end{cases}
\qquad
\frac{\rmd}{\rmd\theta_k}W_k(\theta_k,\alpha_k(\theta_k))=\alpha_k(\theta_k).
\end{equation}

\begin{proposition}[Buyer's response]\label{prop:ex-response}
Suppose that \cref{eq:ex-small,ass:ex-costs,ass:ex-interior} hold. For every $\theta\in\Theta$, the response set $\mcR(\theta)$ is the singleton $\{r(\theta)\}$, where $r(\theta)=(x(\theta),\alpha(\theta))$ is given by \eqref{eq:ex-alpha} and by \eqref{eq:ex-u}--\eqref{eq:ex-e} evaluated at $\alpha=\alpha(\theta)$. The map $r$ is continuous. Consequently, optimistic and pessimistic equilibria coincide and exist, by \cref{remdedfstack}(b) and \cref{thm:existence}.
\end{proposition}
\begin{proof}
Uniqueness follows from \cref{prop:ex-conditional}, the strict convexity of $W_k(\theta_k,\cdot)$ and the product structure of the buyer's problem. Continuity of $r$ is immediate from the explicit formulas.
\end{proof}

\begin{remark}\label{rem:ex-boundary}
Formula \eqref{eq:ex-alpha} does not depend on  \cref{ass:ex-interior}. Indeed, for every fixed $x$, the dependence of \eqref{eq:ex-CB} on $\alpha_k$ is only through $W_k(\theta_k,\alpha_k)m_k(x)$, with $m_k(x)>0$, so that \eqref{eq:ex-alpha} is the unique optimal coverage at every $x$. Substituting it into \eqref{eq:ex-CB} leaves an objective which, by the Hessian computation in the proof of \cref{prop:ex-conditional}, is strictly convex in $(\log u,d,e)$ on the logarithmic image of $K$. Therefore, under \cref{eq:ex-small} and $\omega\ne0$ alone, $\mcR(\theta)$ is a singleton for every $\theta\in\Theta$, possibly with an operational choice on the boundary of $K$, and the conclusions of \cref{prop:ex-response} on equilibrium existence remain valid. 
However, closed-form controls and the explicit insurer problem below need not survive binding operational constraints.
\end{remark}

\subsection{The insurer's problem and the explicit equilibrium}\label{ss:ex-insurer}

We now move on to study the insurer's problem.
By \cref{prop:ex-response}, the insurer solves \eqref{eq:unique-risk-problem}.
This simplification enables us to prove the following theorem concerning existence and uniqueness of Stackelberg equilibria for this model together with a characterization of their explicit expression.

\begin{theorem}[Explicit Stackelberg equilibrium]\label{thm:ex-equilibrium}
Suppose that \cref{eq:ex-small,ass:ex-costs,ass:ex-interior} hold, and that $\overline\theta_k\ge\gamma_B\Gamma_k$ for $k=1,2$. Then there exists a unique Stackelberg equilibrium $(\theta^*,x^*,\alpha^*)$. For $k=1,2$, the equilibrium insured share $\alpha_k^*$ is the unique root in $(0,1)$ of
\begin{equation}\label{eq:ex-poly}
p_k(\alpha)=\frac{\gamma_B^2\Gamma_k}{2}\alpha^2-(2\gamma_B+\gamma_S)(1+\frac{\gamma_B\Gamma_k}{2})\alpha+\gamma_B(1+\frac{\gamma_B\Gamma_k}{2}),
\end{equation}
explicitly
\begin{equation}\label{eq:ex-alphastar}
\alpha_k^*=\frac{2\gamma_B(1+\frac{\gamma_B\Gamma_k}{2})}{(2\gamma_B+\gamma_S)(1+\frac{\gamma_B\Gamma_k}{2})+\sqrt{(2\gamma_B+\gamma_S)^2(1+\frac{\gamma_B\Gamma_k}{2})^2-4\gamma_B^2\frac{\gamma_B\Gamma_k}{2}(1+\frac{\gamma_B\Gamma_k}{2})}},
\end{equation}
and the equilibrium loading is $\theta_k^*=\gamma_B\Gamma_k(1-\alpha_k^*)$. \\
The equilibrium operational choice $x^*$ is given by \eqref{eq:ex-u}--\eqref{eq:ex-e} at $(\theta^*,\alpha^*)$. \\
Both loadings are interior in $[0,\overline\theta_k]$, both insured shares are interior in $[0,1]$.
\end{theorem}
\begin{proof}
Observe from \eqref{eq:ex-alpha} that if $\theta_k>\gamma_B\Gamma_k$, then $\alpha_k(\theta_k)=0$ and component $k$ does not contribute to $C_S$. For $0\leq\theta_k\leq\gamma_B\Gamma_k$, we have $\theta_k=\gamma_B\Gamma_k(1-\alpha_k)$, so that $\theta_k\mapsto\alpha_k(\theta_k)$ is a decreasing bijection from $[0,\gamma_B\Gamma_k]$ onto $[0,1]$, and
\begin{equation}\label{eq:ex-Wpath}
W_k(\gamma_B\Gamma_k(1-\alpha_k),\alpha_k)=1+\frac{\gamma_B\Gamma_k}{2}(1-\alpha_k^2).
\end{equation}
Substituting \eqref{eq:ex-meanopt} and \eqref{eq:ex-Wpath} into \eqref{eq:ex-CS}, the insurer's risk separates into
\begin{equation}\label{eq:ex-CSpath}
C_S(\theta,r(\theta))=y_1g_1(\alpha_1)+(y_0+y_2)g_2(\alpha_2),\qquad
g_k(\alpha)=\frac{\Gamma_k\bigl(\gamma_S\alpha^2/2-\gamma_B\alpha(1-\alpha)\bigr)}{1+\frac{\gamma_B\Gamma_k}{2}(1-\alpha^2)},\qquad\alpha\in[0,1],
\end{equation}
with $\alpha_k=\alpha_k(\theta_k)$. The insurer earns a strictly positive profit on component $k$, that is $g_k(\alpha)<0$, exactly when $0<\alpha<2\gamma_B/(2\gamma_B+\gamma_S)$.

A direct computation gives
\[
g_k'(\alpha)=-\frac{\Gamma_k\,p_k(\alpha)}{\bigl(1+\frac{\gamma_B\Gamma_k}{2}(1-\alpha^2)\bigr)^2}.
\]
Now $p_k(0)=\gamma_B(1+\frac{\gamma_B\Gamma_k}{2})>0$, $p_k(1)=-\gamma_B-\gamma_S(1+\frac{\gamma_B\Gamma_k}{2})<0$, and $p_k'(\alpha)=2\frac{\gamma_B^2\Gamma_k}{2}\alpha-(2\gamma_B+\gamma_S)(1+\frac{\gamma_B\Gamma_k}{2})<0$ on $[0,1]$. Hence $p_k$ has a unique root $\alpha_k^*\in(0,1)$; $g_k$ is strictly decreasing on $[0,\alpha_k^*]$ and strictly increasing on $[\alpha_k^*,1]$. Formula \eqref{eq:ex-alphastar} is the smaller root of $p_k$, written in rationalized form. Since $g_k<0$ on $(0,2\gamma_B/(2\gamma_B+\gamma_S))$, the minimum of $g_k$ is strictly negative, so neither zero coverage nor withdrawal is optimal. Because $\Theta$ is a rectangle containing $[0,\gamma_B\Gamma_1]\times[0,\gamma_B\Gamma_2]$, and loadings above $\gamma_B\Gamma_k$ yield the same value as $\alpha_k=0$, minimizing \eqref{eq:ex-CSpath} over $\Theta$ reduces to minimizing each $g_k$ separately over $[0,1]$. The bijection $\theta_k=\gamma_B\Gamma_k(1-\alpha_k)$ yields a unique optimal loading $\theta_k^*\in(0,\gamma_B\Gamma_k)$. Uniqueness of the buyer's response (\cref{prop:ex-response}) concludes the proof.
\end{proof}
If a coupled constraint on the loadings, such as $\theta_1\le\theta_2$, is added to $\Theta$, \cref{thm:ex-equilibrium} still applies whenever its unconstrained optimum is feasible; this is the case for $\theta_1\le\theta_2$ when $\Gamma_1\le\Gamma_2$, by \cref{prop:ex-statics-insurer} below.

\begin{proposition}\label{prop:ex-statics-insurer}
Under the assumptions of \cref{thm:ex-equilibrium}, at fixed $\gamma_B,\gamma_S$ the equilibrium insured share $\alpha_k^*$ and the equilibrium loading $\theta_k^*$ are strictly increasing functions of $\Gamma_k$. In particular, $\Gamma_1<\Gamma_2$ implies $\alpha_1^*<\alpha_2^*$ and $\theta_1^*<\theta_2^*$. Moreover,
\begin{equation}\label{eq:ex-eff}
\alpha_k^*<\alpha^{\mathrm{eff}}=\frac{\gamma_B}{\gamma_B+\gamma_S}.
\end{equation}
\end{proposition}
\begin{proof}
It suffices to differentiate with respect to $\zeta_k=\gamma_B\Gamma_k/2$; we drop the index $k$. Write $p(\alpha,\zeta)$ for \eqref{eq:ex-poly}. Then $\partial_\alpha p<0$ on $[0,1]$, and $\partial_\zeta p=\gamma_B\alpha^2-(2\gamma_B+\gamma_S)\alpha+\gamma_B$. Using $p(\alpha^*,\zeta)=0$, one finds $\partial_\zeta p(\alpha^*,\zeta)=\gamma_B(\alpha^*)^2/(1+\zeta)>0$, so that $\rmd\alpha^*/\rmd\zeta=-\partial_\zeta p/\partial_\alpha p>0$. For the loading, $\theta^*=2\zeta(1-\alpha^*)$ and
\[
\frac{\rmd\theta^*}{\rmd\zeta}=\frac{2\bigl[(1-\alpha^*)|\partial_\alpha p|-\zeta\,\partial_\zeta p\bigr]}{|\partial_\alpha p|}
=\frac{2\bigl[\gamma_B\zeta(1-\alpha^*)^2+(2\gamma_B+\gamma_S)(1-\alpha^*)+\gamma_S\zeta\bigr]}{|\partial_\alpha p|}>0,
\]
where $\partial_\alpha p$ is evaluated at $(\alpha^*,\zeta)$ and the second equality is an algebraic identity. Finally, $\alpha^{\mathrm{eff}}$ minimizes the sum $\frac{\gamma_B}2(1-\alpha)^2+\frac{\gamma_S}2\alpha^2$ of the two variance penalties per unit of $\Gamma m$ at fixed losses, and
\[
p(\alpha^{\mathrm{eff}},\zeta)=-\frac{\gamma_B^2}{\gamma_B+\gamma_S}\left(1+\frac{\gamma_S\zeta}{\gamma_B+\gamma_S}\right)<0.
\]
Since $p(\cdot,\zeta)$ is decreasing with root $\alpha^*$, \eqref{eq:ex-eff} follows.
\end{proof}
Thus, by exercising its pricing power, the insurer induces less coverage than efficient risk sharing of \emph{fixed} losses would prescribe. We interpret \cref{prop:ex-statics-insurer} and illustrate it numerically in \cref{ss:ex-numerics}, see \Cref{fig:ex-eff}.

\subsection{AI Hazard: Insurance-induced deployment and systemic exposure}\label{ss:ex-amplification}
 
As discussed in \cref{ss:ex-specification}, our model excludes moral hazard in the informational sense. However, insurance can still affect the buyer's operational choices, even when these are observed by the insurer and reflected in the premium \eqref{eq:ex-premium}. The explicit solution of our model allows us to investigate whether the increase in expected systemic losses is due to a wider use of AI or to weaker risk mitigation.

As a benchmark, consider the buyer's optimal operational choice in the absence of insurance, that is, the minimizer $x^0=(u^0,d^0,e^0)$ of $c(x)+\rho_B\bigl(-L_1(x)-L_2(x)\bigr)$ over $K$. Since this objective equals $C_B(\theta,x,(0,0))$ for every $\theta$, \cref{prop:ex-conditional} shows that, under \cref{eq:ex-small}, \ref{ass:ex-costs} and \ref{ass:ex-interior}, $x^0$ is unique and given by \eqref{eq:ex-u}--\eqref{eq:ex-e} with $W_k=W_k^0=1+\frac{\gamma_B\Gamma_k}{2}$. Let $(\theta^*,x^*,\alpha^*)$ be the equilibrium of \cref{thm:ex-equilibrium}, and $W_k^*=W_k(\theta_k^*,\alpha_k^*)$.

\begin{proposition}[Risk amplification without weaker systemic mitigation]\label{prop:ex-amplification}
Under the assumptions of \cref{thm:ex-equilibrium},
\begin{equation}\label{eq:ex-amp-main}
u^*>u^0,\qquad m_1(x^*)>m_1(x^0),\qquad m_2(x^*)>m_2(x^0),\qquad a_2d^*+b_2e^*=a_2d^0+b_2e^0.
\end{equation}
More precisely,
\begin{equation}\label{eq:ex-amp-ratios}
\frac{m_k(x^*)}{m_k(x^0)}=\frac{1+\frac{\gamma_B\Gamma_k}{2}}{1+\frac{\gamma_B\Gamma_k}{2}\bigl(1-(\alpha_k^*)^2\bigr)}>1,\quad k=1,2,\qquad
\frac{u^*}{u^0}=\left(\frac{m_2(x^*)}{m_2(x^0)}\right)^{1/\nu}.
\end{equation}
In particular, the increase in expected systemic losses is entirely attributable to the increase in deployment, once the controls have been optimally adjusted.
\end{proposition}
\begin{proof}
By \eqref{eq:ex-Wpath}, $W_k^*=1+\frac{\gamma_B\Gamma_k}{2}(1-(\alpha_k^*)^2)<1+\frac{\gamma_B\Gamma_k}{2}=W_k^0$, since $\alpha_k^*>0$ by \cref{thm:ex-equilibrium}. The claims follow from \eqref{eq:ex-u}, \eqref{eq:ex-meanopt} and \eqref{eq:ex-mitigation}.
\end{proof}

The individual controls, on the other hand, may move in either direction. As in the proof of \cref{prop:ex-conditional}, \eqref{eq:ex-d}--\eqref{eq:ex-e} give $d^*-d^0=\frac{b_2}{\omega}\bigl[\log(W_1^*/W_1^0)-\frac1\nu\log(W_2^*/W_2^0)\bigr]$ and $a_2(d^*-d^0)+b_2(e^*-e^0)=0$. Hence, by \eqref{eq:ex-meanopt},
\begin{equation}\label{eq:ex-amp-controls}
d^*-d^0=\frac{b_2}{\omega}\left[\frac1\nu\log\frac{m_2(x^*)}{m_2(x^0)}-\log\frac{m_1(x^*)}{m_1(x^0)}\right],\qquad
e^*-e^0=-\frac{a_2}{b_2}(d^*-d^0),
\end{equation}
so that
\begin{equation}\label{eq:ex-amp-signs}
d^*>d^0\ \Longleftrightarrow\ \frac{m_2(x^*)}{m_2(x^0)}<\left(\frac{m_1(x^*)}{m_1(x^0)}\right)^\nu
\ \Longleftrightarrow\ \frac{W_2^*}{W_2^0}>\left(\frac{W_1^*}{W_1^0}\right)^\nu
\ \Longleftrightarrow\ e^*<e^0.
\end{equation}
If the inequalities in \eqref{eq:ex-amp-signs} are reversed, so are the conclusions; with equality neither control changes. In other words, insurance shifts effort between design controls and oversight, in a direction that depends on the parameters, but it does not change the aggregate systemic mitigation factor $\rme^{-a_2d-b_2e}$. So when a common AI model is deployed more widely (i.e., $u$ increases), total systemic exposure can increase even though aggregate systemic mitigation remains unchanged; only the split between the two controls changes.

How large this effect is depends on how much coverage is bought. To measure it, let the insurer lower the systemic loading $\theta_2$, keeping the ordinary loading $\theta_1$ fixed, and let the buyer respond optimally. By \eqref{eq:ex-alpha}, the buyer then increases its systemic coverage, $\alpha_2=1-\theta_2/(\gamma_B\Gamma_2)$, so that we can equivalently parametrize this change by $\alpha_2$, with $\theta_2=\gamma_B\Gamma_2(1-\alpha_2)$. Since $\theta_1$ is fixed, only the systemic weight changes, and by \eqref{eq:ex-Wpath} it equals $W_2=1+\frac{\gamma_B\Gamma_2}{2}(1-\alpha_2^2)$. As $m_2=(y_0+y_2)/W_2$ by \eqref{eq:ex-meanopt} and $u$ is proportional to $W_2^{-1/\nu}$ by \eqref{eq:ex-u}, we obtain
\begin{equation}\label{eq:ex-amp-elasticity}
\frac{\rmd\log m_2}{\rmd\alpha_2}=\frac{\gamma_B\Gamma_2\alpha_2}{1+\frac{\gamma_B\Gamma_2}{2}(1-\alpha_2^2)}>0,\qquad
\frac{\rmd\log u}{\rmd\alpha_2}=\frac1\nu\,\frac{\rmd\log m_2}{\rmd\alpha_2}.
\end{equation}
This sensitivity is increasing in the product $\gamma_B\Gamma_2$ and in $\alpha_2$. Thus, an additional unit of systemic coverage raises expected systemic losses and deployment more when the buyer is more risk averse, when the gap $\Gamma_2$ is larger, and when coverage is already high.

Although insurance purchasing increases expected losses, both agents benefit from the equilibrium contract.
What insurance changes is the cost of bearing uncertainty: it makes each unit of expected loss cheaper to bear once risk is taken into account.
Indeed, even if the buyer kept its uninsured operational choice $x^0$, purchasing insurance at $(\theta^*,\alpha^*)$ would yield the following change in its objective function
\[
\sum_{k=1}^2(W_k^*-W_k^0)m_k(x^0)
=-\sum_{k=1}^2\frac{\gamma_B\Gamma_k}{2}(\alpha_k^*)^2m_k(x^0)<0.
\]
Optimizing the operational choices can only improve the buyer's objective further. Similarly, the insurer benefits from the contract, since its equilibrium risk is strictly negative, whereas it is zero without insurance. Thus, the increase in expected systemic losses does not necessarily imply a welfare loss.
To decide whether the resulting deployment is too large from a social point of view, one would need a social objective that includes the benefits of deployment and any harm that is external or cannot be insured.  What the model predicts is more specific: \emph{risk transfer can increase systemic AI exposure through more deployment, rather than through weaker aggregate systemic mitigation}.

\subsection{Numerical illustration}\label{ss:ex-numerics}
We use the parameters in \Cref{tab:ex-parameters}. Monetary quantities are expressed in a fixed unit; the values are illustrative and are not estimated from data. The operational box is
\begin{equation}\label{eq:ex-numK}
K=[4,21]\times[3.1,3.8]\times[0.65,2.85]
\end{equation}
for every parameter choice considered, and $\Theta=[0,8]^2$.

\begin{table}[!htbp]
\centering
\begin{tabular}{llll}
\toprule
Parameter&Value&Parameter&Value\\\midrule
$c_1,\,c_2,\,\lambda$&$0.08,\ 0.05,\ 0.002$&$\nu,\,b$&$1.5,\ 0.30$\\
$a_1,\,b_1$&$0.5,\ 2$&$a_2,\,b_2$&$1.5,\ 0.4$\\
$A_D,\,A_E$&$0.025,\ 0.03$&$\gamma_S$&$0.30$\\
$\Gamma_1$&$1$&$\gamma_B$&$0.2,\ 0.4,\ 0.6$\\
$\Gamma_2$&$4,\ 8,\ 12$&$\Theta$&$[0,8]^2$\\\bottomrule
\end{tabular}
\caption{Parameters of the numerical illustration.}\label{tab:ex-parameters}
\end{table}

These parameters satisfy all the assumptions of \cref{ss:ex-buyer,ss:ex-insurer}. Indeed, \eqref{eq:ex-costorder} holds, since $a_1/b_1=1/4<A_D/A_E=5/6<a_2/b_2=15/4$, and $y_1=y_2=0.0125$, $y_0\approx0.179>0$. Moreover, for all parameters used below, the weights satisfy $1\le W_k\le9$ and the price caps exceed the no-insurance thresholds, $\gamma_B\Gamma_k\le8$; over this range, the optimal controls satisfy $u\in(4.63,20.03)$, $d\in(3.19,3.72)$ and $e\in(0.76,2.73)$, so that \cref{ass:ex-interior} holds, and $\max\{\gamma_B,\gamma_S\}\max_K(m_1+m_2)<0.2$, so that \cref{eq:ex-small} holds.

\begin{figure}[!htbp]
\centering
\includegraphics[width=\textwidth]{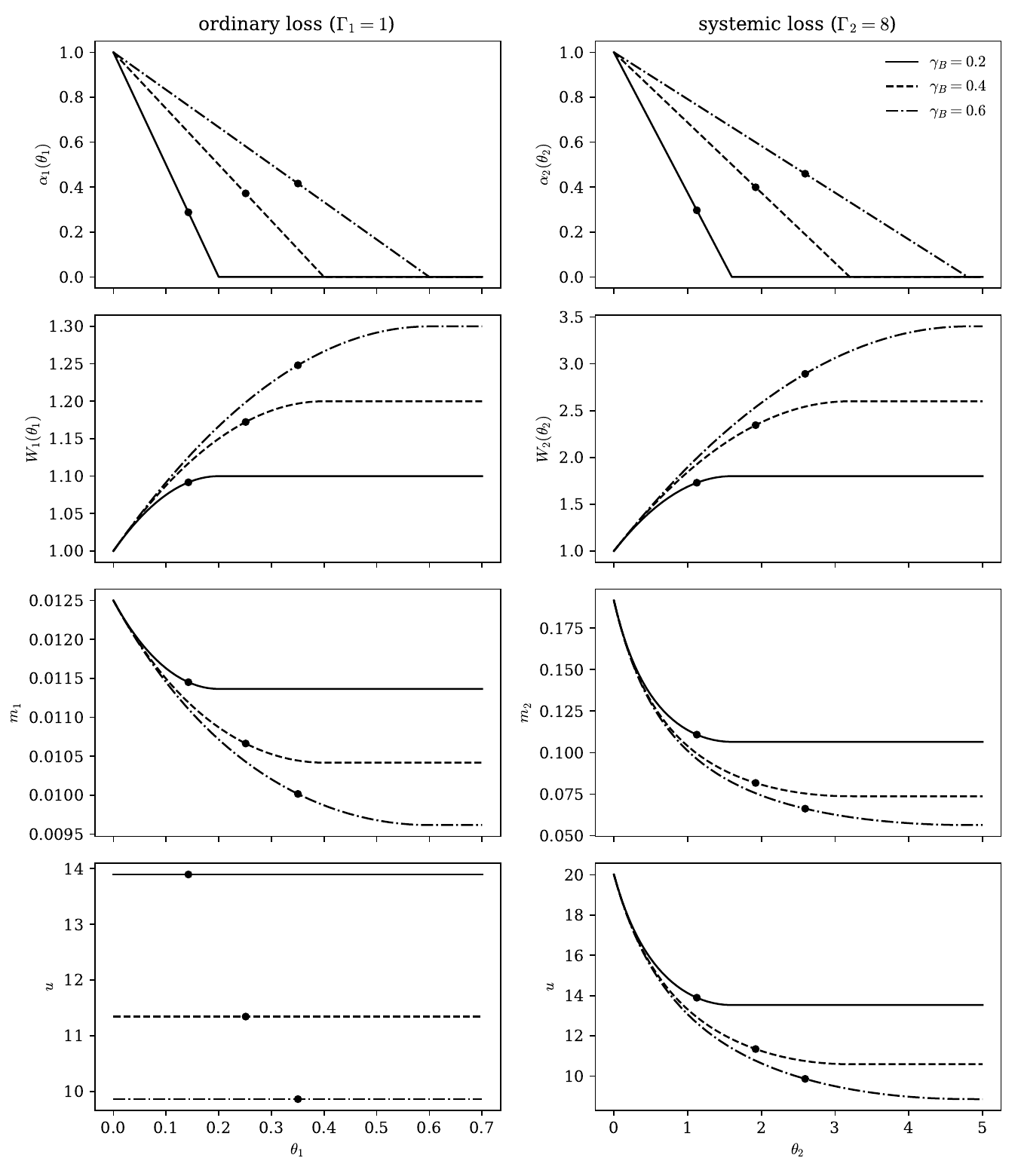}
\caption{From top to bottom: optimal insured share $\alpha_k(\theta_k)$, weight $W_k(\theta_k)=W_k(\theta_k,\alpha_k(\theta_k))$, optimal expected loss $m_k$ and optimal deployment $u$, as functions of the loading of the corresponding component, for $\Gamma_1=1$ (left), $\Gamma_2=8$ (right) and different values of $\gamma_B$. Dots mark the equilibrium loadings; no coverage is purchased beyond the thresholds $\theta_k=\gamma_B\Gamma_k$.}\label{fig:ex-cov-theta}
\end{figure}

\begin{figure}[!htbp]
\centering
\includegraphics[width=\textwidth]{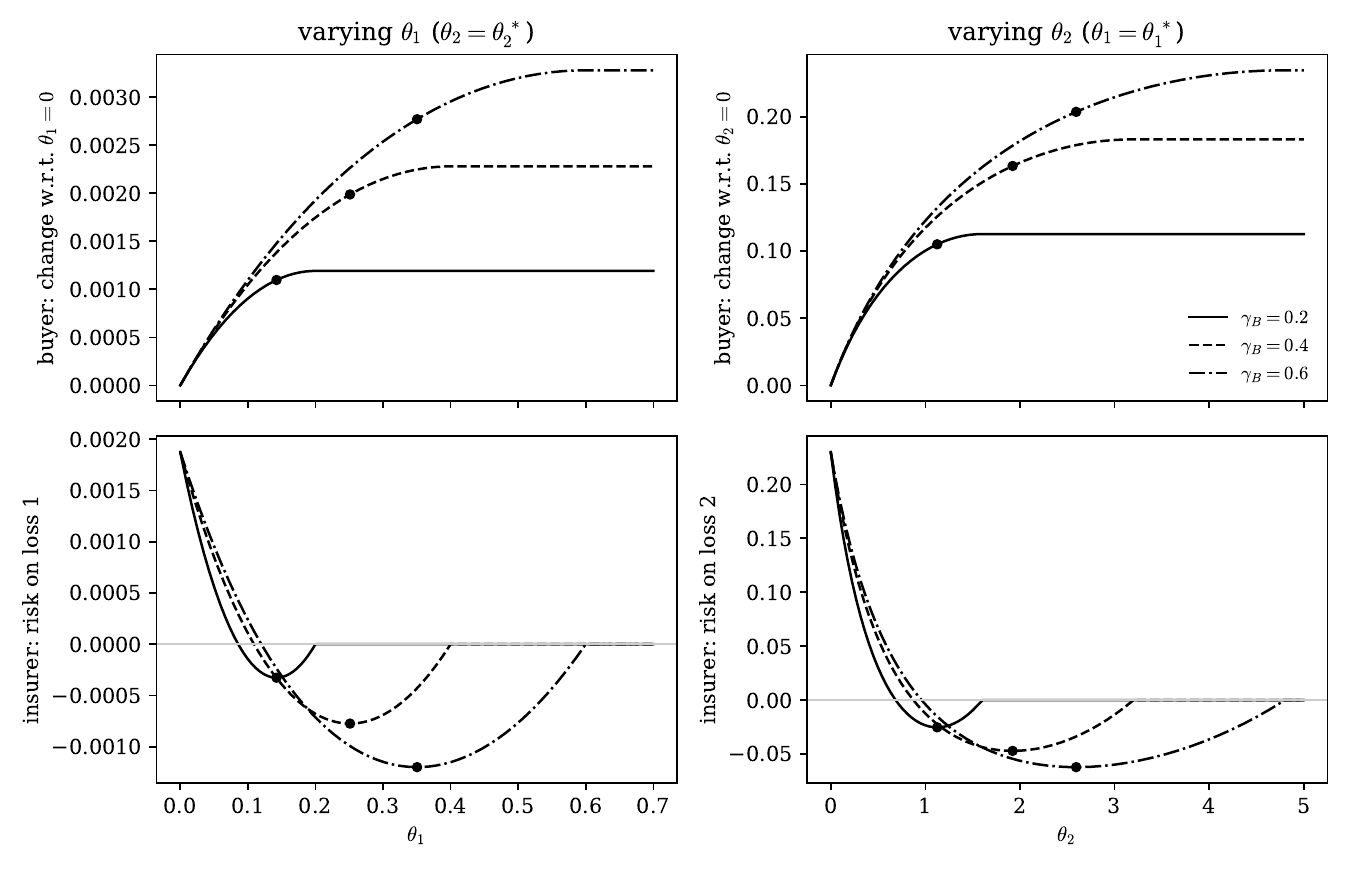}
\caption{Top: change in the buyer's optimal risk with respect to $\theta_k=0$. Bottom: insurer's risk on loss $k$, $\bigl(\frac{\gamma_S\Gamma_k}{2}\alpha_k^2-\theta_k\alpha_k\bigr)m_k$, evaluated at the buyer's response. Left: varying $\theta_1$ with $\theta_2=\theta_2^*$; right: varying $\theta_2$ with $\theta_1=\theta_1^*$. Dots mark the equilibrium loadings, at which the insurer's risk is minimal.}\label{fig:ex-risks-theta}
\end{figure}

\paragraph{Optimal coverage as a function of the loadings.} \Cref{fig:ex-cov-theta,fig:ex-risks-theta} display the buyer's response of \cref{prop:ex-response} as one loading varies, the other being fixed at its equilibrium value $\theta_{3-k}^*$ of \cref{thm:ex-equilibrium}; all quantities are evaluated at the optimal operational choice \eqref{eq:ex-u}--\eqref{eq:ex-e}. We take $(\Gamma_1,\Gamma_2)=(1,8)$, $\gamma_S=0.3$ and $\gamma_B\in\{0.2,0.4,0.6\}$, and dots mark the equilibrium loadings $\theta_k^*$.

\Cref{fig:ex-cov-theta} shows the steps through which a loading affects the buyer. The insured share \eqref{eq:ex-alpha} decreases linearly in $\theta_k$, with slope $-1/(\gamma_B\Gamma_k)$, and vanishes from the threshold $\gamma_B\Gamma_k$ on, that is, from $0.2$, $0.4$, $0.6$ for ordinary losses and from $1.6$, $3.2$, $4.8$ for systemic losses. The weight \eqref{eq:ex-Wtheta} increases from $1$, its value under full coverage at zero loading, to its value $1+\gamma_B\Gamma_k/2$ without insurance, with slope equal to the insured share; it is therefore concave and flat beyond the threshold. Finally, the optimal expected loss $m_k=y_k/W_k$, with $y_2$ replaced by $y_0+y_2$, decreases with the loading in exactly the inverse proportion. Cheaper coverage thus raises the expected losses the buyer chooses to bear, and more so for more risk averse buyers, whose uninsured weight is larger.

The bottom row shows the corresponding deployment. Deployment does not respond to the ordinary loading, since it depends on $W_2$ only, but it falls steeply as the systemic loading increases: as $\theta_2$ increases from $0$ to the threshold $\gamma_B\Gamma_2$, deployment falls from $20.02$ to $13.53$, $10.59$ and $8.85$ for $\gamma_B=0.2,0.4,0.6$, respectively, so that full systemic coverage at zero loading would almost double deployment for $\gamma_B=0.4$, with respect to the uninsured choice.

\Cref{fig:ex-risks-theta} reports the two agents' risks. By \eqref{eq:ex-value}, the buyer's optimal risk changes, with respect to $\theta_k=0$, by $y_1\log W_1$ or $(y_0+y_2)\log W_2$; it increases with the loading at the rate $y_1\alpha_1/W_1$ or $(y_0+y_2)\alpha_2/W_2$ and is constant beyond the threshold, where no coverage is purchased. The insurer's risk on component $k$, evaluated at the buyer's response, is positive at $\theta_k=0$, where full coverage is sold without loading, becomes negative for intermediate loadings, and vanishes beyond the threshold. Its minimum is attained at $\theta_k^*$, in accordance with \cref{thm:ex-equilibrium}.

\paragraph{Equilibrium.} For $\gamma_B=0.4$, $\gamma_S=0.3$ and $(\Gamma_1,\Gamma_2)=(1,8)$, \Cref{tab:ex-equilibrium} reports the equilibrium of \cref{thm:ex-equilibrium}, together with the buyer's optimal choice $x^0$ without insurance; a direct numerical minimization of the buyer's problem at $\theta^*$ reproduces the closed-form response. We use these values as a benchmark in the rest of the section.

\begin{table}[!htbp]
\centering
\begin{tabular}{lrr}
\toprule
Quantity&Equilibrium&No insurance\\\midrule
$(\alpha_1,\alpha_2)$&$(0.37202437,\ 0.39931870)$&$(0,\ 0)$\\
$(\theta_1,\theta_2)$&$(0.25119025,\ 1.92218017)$&--\\
$u$&$11.34328389$&$10.58853590$\\
$d$&$3.56620144$&$3.57270383$\\
$e$&$1.33040372$&$1.30601976$\\
$(m_1,m_2)$&$(0.01066262,\ 0.08173867)$&$(0.01041667,\ 0.07371795)$\\
Premium $\Pi$&$0.10034248$&$0$\\
Insurer's risk $C_S$&$-0.04787418$&$0$\\\bottomrule
\end{tabular}
\caption{Stackelberg equilibrium and the buyer's optimal choice without insurance, for $\gamma_B=0.4$, $\gamma_S=0.3$, $(\Gamma_1,\Gamma_2)=(1,8)$. No loading is defined without insurance, which is indicated by a dash.}\label{tab:ex-equilibrium}
\end{table}

\begin{figure}[!htbp]
\centering
\includegraphics[width=\textwidth]{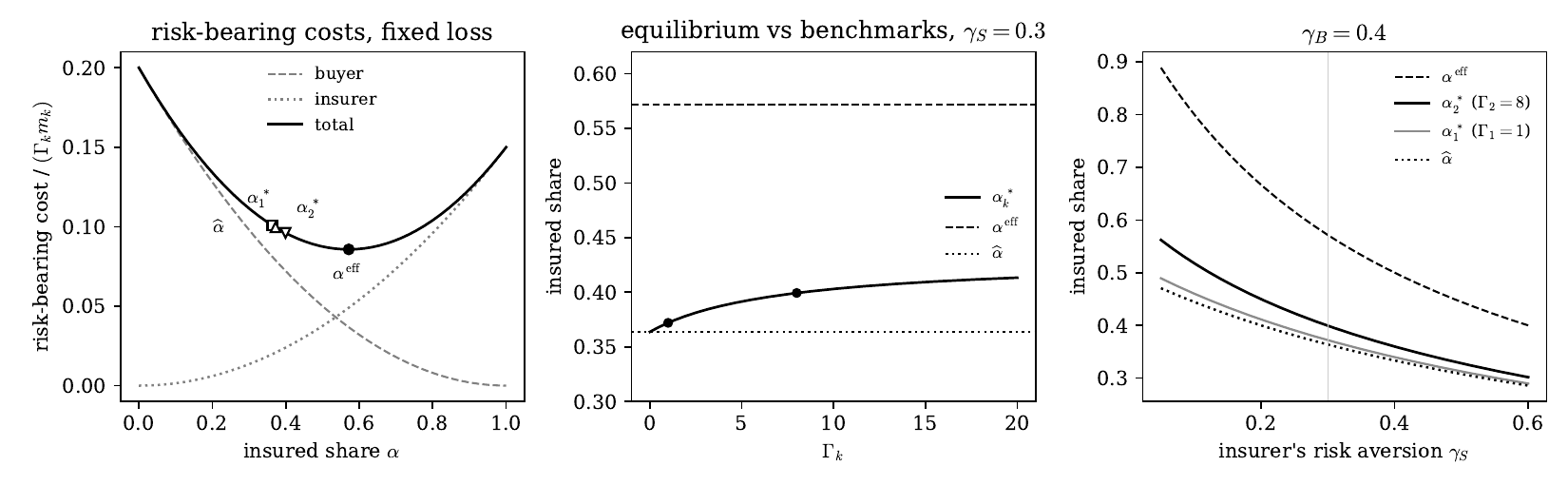}
\caption{Efficient versus equilibrium risk sharing, for $\gamma_B=0.4$. Left: risk-bearing costs of the buyer, of the insurer and in total, per unit of $\Gamma_km_k$, as functions of the insured share of a fixed loss, for $\gamma_S=0.3$; markers show $\widehat\alpha$, $\alpha_1^*$, $\alpha_2^*$ and $\alpha^{\mathrm{eff}}$. Middle: equilibrium insured share $\alpha_k^*$ as a function of $\Gamma_k$, for $\gamma_S=0.3$, with dots at $\Gamma_1=1$ and $\Gamma_2=8$. Right: $\alpha^{\mathrm{eff}}$, $\alpha_1^*$, $\alpha_2^*$ and $\widehat\alpha$ as functions of $\gamma_S$; the vertical line marks $\gamma_S=0.3$.}\label{fig:ex-eff}
\end{figure}

\paragraph{The equilibrium contract and efficient risk sharing.} We now interpret \cref{prop:ex-statics-insurer} with the help of \Cref{fig:ex-eff}, for $\gamma_B=0.4$.

\emph{What the contract depends on.} Along the buyer's response, the insurer's risk is $y_1\,g_1(\alpha_1)+(y_0+y_2)\,g_2(\alpha_2)$ by \eqref{eq:ex-CSpath}. The constants $y_0,y_1,y_2$ contain all the cost and benefit parameters, but they only multiply each term, and multiplying a function by a positive constant does not change its minimizer. The functions $g_k$ involve only $\gamma_B$, $\gamma_S$ and $\Gamma_k$. Hence the equilibrium insured shares and loadings are the same whether the AI system is cheap or expensive to control, or deployed at a large or small scale: these parameters change how much is insured, not the terms of the contract. In particular, the insured shares and loadings in \Cref{tab:ex-equilibrium} depend on the parameters of \Cref{tab:ex-parameters} only through $\gamma_B$, $\gamma_S$ and $\Gamma_1,\Gamma_2$, whereas the operational choices, expected losses and premium also depend on the cost and benefit parameters.

\emph{Why coverage and loading both increase with $\Gamma_k$.} The insurer acts as a monopolist facing the demand for coverage $\alpha_k(\theta_k)=1-\theta_k/(\gamma_B\Gamma_k)$ in \eqref{eq:ex-alpha}. A larger $\Gamma_k$ has two effects. First, the buyer values coverage more: it buys more at every loading, and the highest loading it accepts, $\gamma_B\Gamma_k$, is larger; facing a stronger demand, the insurer both raises its price and sells more. Second, coverage lowers the buyer's cost of expected losses, $W_k=1+\frac{\gamma_B\Gamma_k}{2}(1-\alpha_k^2)$, and therefore raises the expected losses being insured; this effect is stronger when $\Gamma_k$ is larger, so selling coverage becomes more attractive. The middle panel of \Cref{fig:ex-eff} shows the resulting increase of $\alpha_k^*$ with $\Gamma_k$, from $0.364$ as the gap vanishes to $0.413$ at $\Gamma_k=20$. Since $\Gamma_1<\Gamma_2$, systemic risk is both more heavily priced and more extensively covered: $\alpha_1^*=0.372<\alpha_2^*=0.399$ and $\theta_1^*=0.251<\theta_2^*=1.922$.

\emph{Efficient sharing and market power.} Consider a loss of type $k$ with \emph{given} expected value $m_k$ and variance $\Gamma_km_k$, and suppose that the insurer takes the share $\alpha$. The buyer then bears the risk cost $\frac{\gamma_B}{2}(1-\alpha)^2\Gamma_km_k$ and the insurer the risk cost $\frac{\gamma_S}{2}\alpha^2\Gamma_km_k$, while the expected loss is paid in full in any case and the premium is a transfer between the two agents. The total cost of bearing the risk,
\[
\left[\frac{\gamma_B}{2}(1-\alpha)^2+\frac{\gamma_S}{2}\alpha^2\right]\Gamma_km_k,
\]
is minimized at
\[
\alpha^{\mathrm{eff}}=\frac{\gamma_B}{\gamma_B+\gamma_S}=\frac{1/\gamma_S}{1/\gamma_B+1/\gamma_S}.
\]
This is the classical efficient sharing rule: each agent bears a share of the risk proportional to its risk tolerance $1/\gamma$. It is efficient in two equivalent senses. First, at any other share, moving towards $\alpha^{\mathrm{eff}}$ and adjusting the premium would make both agents better off. Second, it is the coverage the buyer would choose under competitive pricing, that is, if the loading were equal to the insurer's marginal cost of bearing risk: by \eqref{eq:ex-alpha}, $\alpha_k(\theta_k)=\alpha^{\mathrm{eff}}$ exactly when $\theta_k=\gamma_S\Gamma_k\alpha^{\mathrm{eff}}$, where the buyer's marginal benefit of coverage, $\gamma_B\Gamma_k(1-\alpha)$, equals the insurer's marginal cost, $\gamma_S\Gamma_k\alpha$. If expected losses did not respond to coverage, the insurer, like any monopolist, would price above this cost and maximize its margin per unit of expected loss, $\Gamma_k\bigl(\gamma_B\alpha(1-\alpha)-\gamma_S\alpha^2/2\bigr)$, selling only $\widehat\alpha=\gamma_B/(2\gamma_B+\gamma_S)$. In our model, more coverage also leads to more deployment and hence to a larger insured base, which gives the insurer an extra reason to sell coverage. Since $p_k(\widehat\alpha)=\frac{\gamma_B^2\Gamma_k}{2}\widehat\alpha^2>0$ and $p_k$ is decreasing with root $\alpha_k^*$, the equilibrium lies in between:
\[
\widehat\alpha<\alpha_k^*<\alpha^{\mathrm{eff}}.
\]
In the example, the insurer is less risk averse than the buyer and should bear more than half of each loss, $\alpha^{\mathrm{eff}}=4/7\approx0.571$, whereas $\widehat\alpha=0.364$. The left panel of \Cref{fig:ex-eff} shows the risk-bearing costs per unit of $\Gamma_km_k$: the total cost equals $0.200$ without insurance and $0.0857$ at $\alpha^{\mathrm{eff}}$, while it is $17.6\%$ above this minimum at $\widehat\alpha$, and $16.2\%$ and $12.1\%$ above it at the equilibrium shares $\alpha_1^*$ and $\alpha_2^*$. Correspondingly, the equilibrium loadings $\theta_1^*=0.251$ and $\theta_2^*=1.922$ exceed the competitive loadings $\gamma_S\Gamma_k\alpha^{\mathrm{eff}}=0.171$ and $1.371$ by $47\%$ and $40\%$. The right panel varies the insurer's risk aversion. As $\gamma_S$ decreases, the efficient share increases quickly, up to $0.889$ for $\gamma_S=0.05$, whereas the equilibrium systemic share only reaches $0.562$: the gap between equilibrium and efficient coverage, and hence the cost of market power, is largest when the insurer is much better able to bear risk than the buyer, that is, when the gains from risk sharing are largest.

\emph{Why this is not a welfare statement.} The share $\alpha^{\mathrm{eff}}$ is efficient only if losses are held fixed. In our model, more coverage raises expected losses through deployment (\cref{prop:ex-amplification}). Whether more coverage would be socially desirable therefore depends on whether the benefits of the additional deployment outweigh the additional expected losses and any harm not reflected in the insured losses, which this comparison does not capture.

\begin{figure}[!htbp]
\centering
\includegraphics[width=\textwidth]{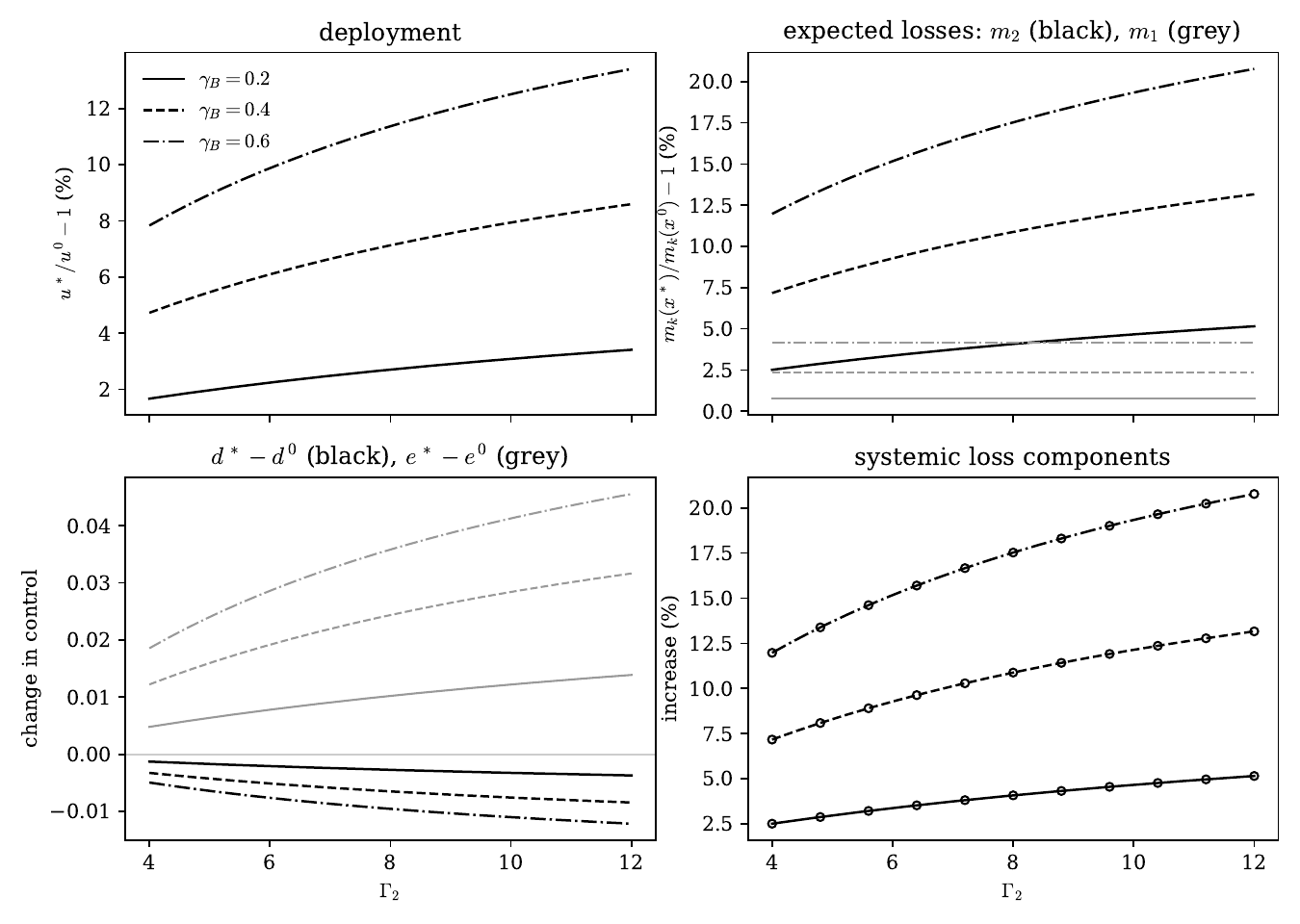}
\caption{Equilibrium versus no insurance, as functions of $\Gamma_2$, for $\Gamma_1=1$ and different values of $\gamma_B$. Top left: relative increase in deployment. Top right: relative increase in expected systemic (black) and ordinary (grey) losses. Bottom left: changes in design controls (black) and oversight (grey). Bottom right: relative increase in the nonmitigable (lines) and mitigable (circles) parts of the expected systemic loss.}\label{fig:ex-amp}
\end{figure}

\begin{figure}[!htbp]
\centering
\includegraphics[width=\textwidth]{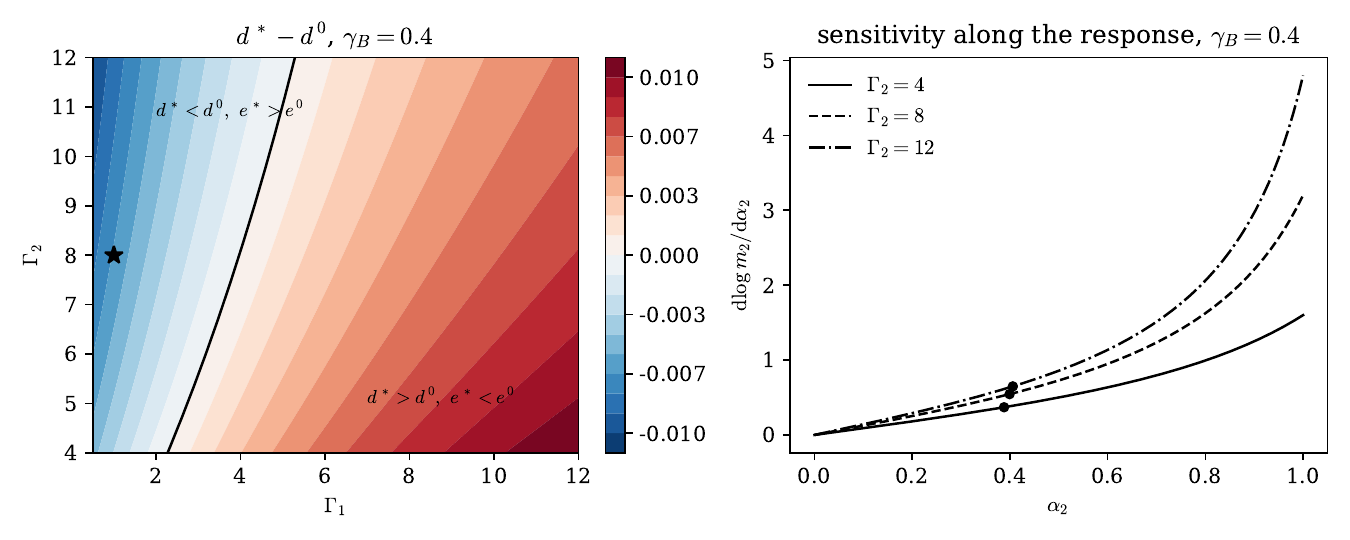}
\caption{Left: change in design controls $d^*-d^0$ as a function of $(\Gamma_1,\Gamma_2)$, for $\gamma_B=0.4$; the black line marks $d^*=d^0$, and the star the benchmark $(\Gamma_1,\Gamma_2)=(1,8)$. Oversight moves in the opposite direction. Right: sensitivity $\rmd\log m_2/\rmd\alpha_2=\nu\,\rmd\log u/\rmd\alpha_2$ along the buyer's response, for $\gamma_B=0.4$ and different values of $\Gamma_2$; dots mark the equilibrium insured share $\alpha_2^*$.}\label{fig:ex-realloc}
\end{figure}

\paragraph{Risk amplification.} \Cref{fig:ex-amp,fig:ex-realloc} illustrate the results of \cref{ss:ex-amplification} by comparing the equilibrium of \cref{thm:ex-equilibrium} with the buyer's optimal choice $x^0$ without insurance. In \Cref{fig:ex-amp}, $\Gamma_1=1$ and $\Gamma_2$ ranges over $[4,12]$. Insurance increases deployment by between $1.7\%$ and $13.4\%$, and expected systemic losses by between $2.5\%$ and $20.8\%$; both effects grow with the buyer's risk aversion and with the gap $\Gamma_2$, as predicted by \eqref{eq:ex-amp-ratios} and \eqref{eq:ex-amp-elasticity}. Expected ordinary losses increase much less, by $0.8\%$, $2.4\%$ and $4.2\%$ for $\gamma_B=0.2,0.4,0.6$, and do not depend on $\Gamma_2$, since $m_1=y_1/W_1$ only involves the ordinary component. Design controls decrease and oversight increases, while the nonmitigable part $\lambda u^\nu$ and the mitigable part $c_2u^\nu\rme^{-a_2d-b_2e}$ of the systemic loss increase by exactly the same percentage, $(u^*/u^0)^\nu-1$. This is the content of \cref{prop:ex-amplification}: the whole increase in systemic losses is due to deployment, and aggregate systemic mitigation is unchanged.

The left panel of \Cref{fig:ex-realloc} shows that the direction in which the two controls are reallocated depends on the parameters, as stated in \eqref{eq:ex-amp-signs}. For $\gamma_B=0.4$, insurance lowers design controls and raises oversight when the systemic gap is large relative to the ordinary one, as in the benchmark $(\Gamma_1,\Gamma_2)=(1,8)$, and it has the opposite effect when $\Gamma_1$ exceeds a threshold, equal to $2.27$, $3.97$ and $5.29$ for $\Gamma_2=4,8,12$, respectively. In all cases $|d^*-d^0|<0.012$, and $e^*-e^0=-(a_2/b_2)(d^*-d^0)$ leaves $a_2d+b_2e$ unchanged. The right panel displays the sensitivity \eqref{eq:ex-amp-elasticity} of expected systemic losses to systemic coverage along the buyer's response: it increases with coverage and with $\Gamma_2$, so that additional systemic coverage amplifies systemic exposure more strongly when coverage is already high. 

\paragraph{Declaration of AI use} OpenAI Codex and Anthropic Claude were used to assist with mathematical discussions and proof review, literature searches, exposition, and LaTeX editing. The authors retain full responsibility for the mathematical content, accuracy of the references, and final version of the manuscript.
\clearpage
\bibliographystyle{abbrv}
\bibliography{References_master}

\appendix
\section{Appendix: auxiliary material}
The following \cref{lem:law} and \cref{prop:continuous} are standard consequences of Skorohod representation, law invariance, and the Lebesgue property (see \cite{Billingsley}, Theorem 6.7). Nevertheless, we provide self contained proofs for the sake of completeness.

\begin{lemma}\label{lem:law}
Let $\rho:L^\infty\to\R$ be law invariant convex risk measure satisfying the Lebesgue property. Suppose that $|X_n|,|X|\le C$ for a common finite $C$, and $\cL(X_n)\Longrightarrow_n\cL(X)$. Then $\rho(X_n)\to\rho(X)$.
\end{lemma}
\begin{proof}
Under the assumptions, there exists a $||\cdot||_\infty$-bounded sequence $(Y_n)_n$ and a $Y\in L^\infty$ such that $\cL(Y_n)=\cL(X_n)$ and $\cL(Y)=\cL(X)$ see e.g. \cite{BurzoniDoldiCompagnoni24} Lemma 3.4. By law invariance and Lebesgue property
$$\rho(X)=\rho(Y)=\lim_n\rho(Y_n)=\lim_n\rho(X_n).$$
\end{proof}

\begin{proposition}\label{prop:continuous}
Under \cref{ass:game}, the functions $C_S$ and $C_B$ are continuous on $\Theta\times K \times \mathcal{A}$.
\end{proposition}
\begin{proof}
Let $(x_n,\alpha^n)\to_n(x,\alpha)$ and write $\mu_n=\cL(L(x_n))$, $\mu=\cL(L(x))$. For bounded continuous $\varphi:\R\to\R$, setting $M:=\sup_k\sup_{x\in K} ||L_k(x)||_\infty$,
\begin{align*}
&\left|\int_{\R^N}\varphi(\alpha^n\cdot z)\,\mu_n(dz)-\int_{\R^N}\varphi(\alpha\cdot z)\,\mu(dz)\right|\\
&\quad\le\sup_{z\in[-M,M]^N}|\varphi(\alpha^n\cdot z)-\varphi(\alpha\cdot z)|
+\left|\int_{\R^N}\varphi(\alpha\cdot z)\,(\mu_n-\mu)(dz)\right|.
\end{align*}
The first term tends to zero:  we have $\sup_{z\in[-M,M]^N}\alpha^n\cdot z$, $\sup_{z\in[-M,M]^N}\alpha\cdot z$ all lie in $[-NM,NM]$, $\alpha^n\cdot z$ converges to $\alpha\cdot z$ uniformly on $[-M,M]^N$, and  $\varphi$ is uniformly continuous on $[-NM,NM]$. At the same time, $|\int_{\R^N}\varphi(\alpha\cdot z)\,(\mu_n-\mu)(dz)|$ tends to zero by weak convergence. Hence $-I(x_n,\alpha^n)\Longrightarrow -I(x,\alpha)$. Replacing $\alpha^n,\alpha$ by $1-\alpha^n,1-\alpha$, an almost identical argument can be repeated for $-R$.  We can then apply \cref{lem:law} to both $\rho_B$ and $\rho_S$. The proof is completed recalling that $c,\Pi$ are taken to be continuous.
\end{proof}

\begin{theorem}[Berge's Theorem, \cite{Aliprantis} Theorem 17.31]\label{thm:berge}
Let $T,A$ be metric spaces, let $C:T\rightrightarrows A$ be continuous with nonempty compact values, and let $f:T\times A\to\R$ be continuous. Then
\[
w(t)=\min_{a\in C(t)}f(t,a)
\]
is continuous, and $t\mapsto\argmin_{a\in C(t)}f(t,a)$ is nonempty, compact-valued, and upper hemicontinuous.
\end{theorem}

\begin{lemma}\label{lem:ex-risk}
For $\gamma>0$, the functional $\rho_\gamma$ in \eqref{eq:ex-risk} is a convex risk measure on $L^\infty$ which is law invariant and has the Lebesgue property. Moreover, for every $Y\in L^\infty$, let $\eta_Y$ be the unique solution of $\E[(Y-\eta)^+]=1/\gamma$. Then
\begin{equation}\label{eq:ex-exact}
\rho_\gamma(-Y)=\eta_Y+\frac1{2\gamma}+\frac\gamma2\,\E\bigl[\bigl((Y-\eta_Y)^+\bigr)^2\bigr],
\end{equation}
and the supremum in \eqref{eq:ex-risk} is uniquely attained at $Z_Y=\gamma(Y-\eta_Y)^+$.
\end{lemma}
\begin{proof}
The function $\eta\mapsto\E[(Y-\eta)^+]$ is continuous, strictly decreasing on $(-\infty,\esssup Y)$, diverges as $\eta\to-\infty$ and vanishes at $\esssup Y$, so $\eta_Y$ is well defined; $Z_Y$ is bounded, nonnegative and $\E[Z_Y]=1$. Writing $Q_Y(Z)=\E[ZY]-(\E[Z^2]-1)/(2\gamma)$, for every admissible $Z$ we have
\[
Q_Y(Z_Y)-Q_Y(Z)=\frac1{2\gamma}\E\bigl[(Z-Z_Y)^2\bigr]+\E\bigl[Z(\eta_Y-Y)^+\bigr]\ge0,
\]
as follows by expanding the square and using $Z_Y/\gamma-Y=-\eta_Y+(\eta_Y-Y)^+$, $Z_Y(\eta_Y-Y)^+=0$ and $\E[Z]=\E[Z_Y]=1$. Equality forces $Z=Z_Y$, and evaluating $Q_Y(Z_Y)$ gives \eqref{eq:ex-exact}.

As a supremum of affine functionals, $\rho_\gamma$ is convex; monotonicity and cash additivity follow from $Z\ge0$ and $\E[Z]=1$. Since $\E[Z^2]\ge1$ with equality at $Z=1$, $\rho_\gamma(0)=0$. Law invariance follows from \eqref{eq:ex-exact}, since $\eta_Y$ and the right-hand side only depend on the law of $Y$. For the Lebesgue property, let $Y_n\to_n Y$ almost surely with $\|Y_n\|_\infty\le M$ for all $n$. Then $-M-1/\gamma\le\eta_{Y_n}\le M$. By bounded convergence, every limit point of $(\eta_{Y_n})_n$ solves the equation defining $\eta_Y$, hence coincides with $\eta_Y$, and $\eta_{Y_n}\to_n\eta_Y$. Bounded convergence in \eqref{eq:ex-exact} gives $\rho_\gamma(-Y_n)\to_n\rho_\gamma(-Y)$.
\end{proof}

\end{document}